\documentclass[%
 reprint,
superscriptaddress,
 amsmath,amssymb,
 aps,
]{revtex4-2}

\usepackage{graphicx}
\usepackage{dcolumn}
\usepackage{bm}

\usepackage{orcidlink}
\usepackage{pdfpages}
\usepackage{pgffor}
\makeatletter
\AtBeginDocument{\let\LS@rot\@undefined}
\makeatother

\begin{document}

\title{Extreme epsilon-near-zero compression rescues optical anisotropy in orthorhombic layered semiconductors from the extreme ultraviolet void}

\author{Domenico Corona \orcidlink{/0000-0001-9053-9744}}
\affiliation{Institut für Festk\"orpertheorie und -Optik, Friedrich-Schiller-Universit\"at Jena, 07743 Jena, Germany}
\affiliation{European Theoretical Spectroscopy Facility (ETSF)}
\author{Caterina Cocchi\orcidlink{0000-0002-9243-9461}}
\affiliation{Institut für Festk\"orpertheorie und -Optik, Friedrich-Schiller-Universit\"at Jena, 07743 Jena, Germany}
\email{caterina.cocchi@uni-jena.de}
\affiliation{Abbe Center of Photonics, Friedrich-Schiller-Universit\"at Jena, 07745 Jena, Germany}

\date{\today}

\begin{abstract}
The apparent collapse of optical anisotropy in the extreme-ultraviolet (XUV) spectrum of layered orthorhombic semiconductors is a 50-year-old puzzle. Using first-principles calculations and introducing an anisotropic figure of merit, we prove that this isotropization is an illusion driven by extreme epsilon-near-zero (ENZ) compression rather than actual symmetry loss. Directional memory survives within narrow ENZ windows of $\lesssim$100~meV and is governed by orbital hybridization across related materials. These findings turn a legacy blind spot into a new frontier for XUV nanophotonics.
\end{abstract}

\maketitle

Layered orthorhombic group-IV monochalcogenides have emerged as a quintessential platform for anisotropic optoelectronics~\cite{yuan+15natn,xia+19nrp}. Thanks to their highly directional response to light~\cite{shi+15nl,li+19acsami,guo+24aom} and the pronounced anisotropy of their bound electron-hole pairs~\cite{malo-kaxi13prb}, these materials have been explored for decades in the search for advanced photonic devices~\cite{tan+17nanoscale,seo+25aom,pan+26natm,cour+26prb} that bypass the performance limits of conventional isotropic semiconductors~\cite{wang+19natcom,dasg+20lpr}. These characteristics have gained renewed relevance with the rise of two-dimensional (2D) materials: their ability to be mechanically exfoliated~\cite{yumi+20rsca,tamu+26nt} and synthesized via chemical vapor deposition~\cite{li+12nano,liu+19acsami,li+22afm}, and their stability under ambient conditions~\cite{hlus+23sr} offer efficient polarization-selective alternatives to transition metal dichalcogenides. 

Germanium sulfide (GeS) is an archetypal layered monochalcogenide semiconductor, which has been investigated for over half a century thanks to its wide band gap and prominently polarized optical spectrum~\cite{veng-buec75pssb,eyma-otto77prb,wile-fehr78prb,paja+84pssb,logo+85prb}. Since the 1970s, a striking contradiction has persisted between this robust low-energy anisotropy and the apparent isotropization of its dielectric function in the deep- to extreme-ultraviolet (XUV) region~\cite{eyma-otto77prb}. Pioneering electron energy loss spectroscopy (EELS) measurements performed by Venghaus and Buchner in 1975~\cite{veng-buec75pssb} revealed the collapse of the loss function into a single curve along all polarization channels. Subsequent experiments by Eymard and Otto~\cite{eyma-otto77prb} confirmed this behavior across the entire family of group-IV monochalcogenides, leading to the consensus that, despite a layered crystal structure, their high-energy response becomes effectively isotropic in the XUV.

First-principles studies have extensively investigated anisotropic excitons~\cite{malo-kaxi13prb} and thermoelectric properties~\cite{toll+24aom} of group-IV monochalcogenide semiconductors, particularly in their monolayer form~\cite{gome+16prb,rang+17prl,este+25npjcm}, leaving XUV spectroscopy of bulk crystals largely unaddressed. The dynamic optical isotropization in these crystals near their bulk plasmon frequency has occasionally been noted in the theoretical literature~\cite{gome-carv15prb} but flagged as a marginal problem likely due to numerical glitches or uncertainties. This issue, however, fundamentally challenges our understanding of solid-state electrodynamics: does the microscopic electronic response genuinely isotropize via high-energy interband delocalization, or does a subtle directional hierarchy survive beneath spectroscopic resolution? Resolving this dichotomy is essential for establishing the fundamental limits of anisotropic plasmonics and epsilon-near-zero (ENZ) phenomena in the XUV regime.

In this Letter, we use \textit{ab initio} calculations to a 50-year-old conundrum, reconciling early observations of dielectric isotropization in group-IV monochalcogenide bulk semiconductors~\cite{veng-buec75pssb,eyma-otto77prb} with symmetries and conservation laws. Focusing on GeS as a relevant case study, we demonstrate that its directional interband transitions induce an extreme ENZ compression, where the zero-crossings of the permittivity along the principal axes are tightly packed within a narrow spectral window of barely 50 meV – a sensitivity that was inaccessible to the $\sim$0.5 eV energy resolution of 1970s EELS instrumentation~\cite{veng-buec75pssb,eyma-otto77prb,otto+77prb}. Furthermore, by comparing GeS with related compounds such as GeSe and black phosphorus (bP), we elucidate how anionic polarizability and orbital hybridization govern the decompression of these ENZ crossings, establishing a universal mechanism for high-energy dielectric anisotropy in layered semiconductors.

\begin{figure*}
    \centering
    \includegraphics[width=\linewidth]{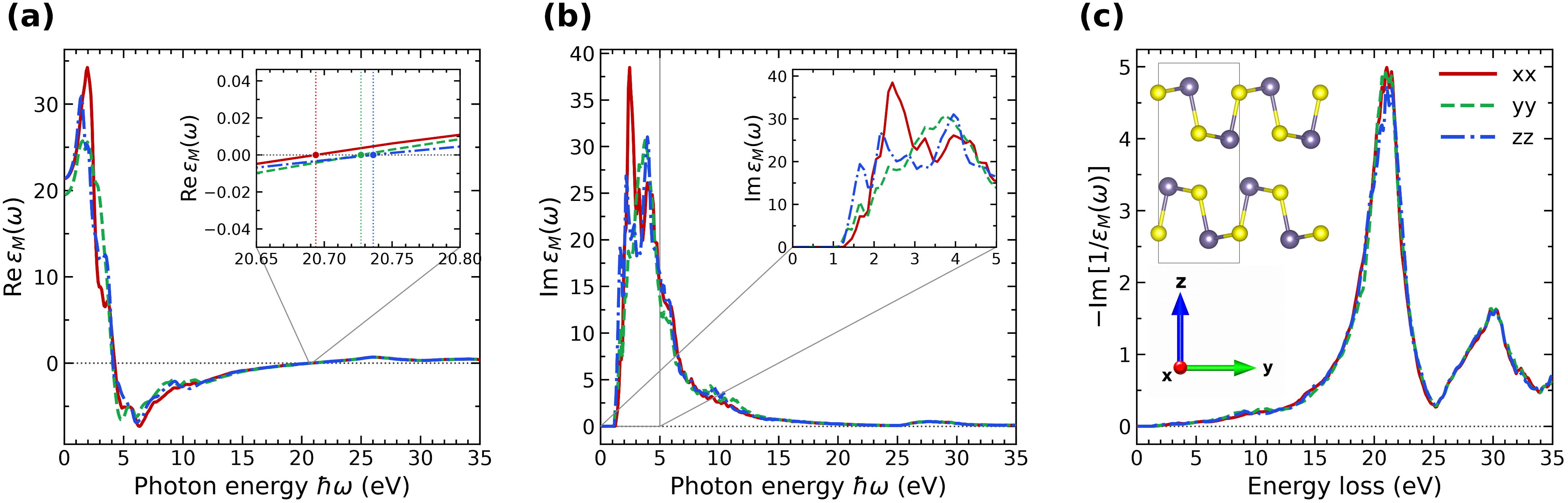}
    \caption{Polarization-resolved optical response of orthorhombic GeS. \textbf{(a)} Real part of the macroscopic dielectric function ($\mathrm{Re}\,\varepsilon_M(\omega)$) along the three principal crystallographic axes ($x,y,z$); the inset highlights the closely spaced roots. \textbf{(b)} Imaginary part of the macroscopic dielectric function  ($\mathrm{Im}\,\varepsilon_M(\omega)$), with the inset emphasizing low-energy anisotropic absorption. \textbf{(c)} Polarization-resolved loss function, $-\mathrm{Im}[1/\varepsilon_M(\omega)]$, with the inset depicting the crystal structure of GeS (Ge and S atoms in violet and yellow, respectively) with the crystallographic axes, mirroring the color code for the curves in the main panels.}
    \label{fig:epsilon}
\end{figure*}

The macroscopic dielectric tensor of orthorhombic GeS reveals two contrasting regimes across the 0--35~eV range. In the low-energy region (0--5~eV), the response is strongly anisotropic: the real ($\textrm{Re}\varepsilon_M$) and imaginary ($\textrm{Im}\varepsilon_M$) components exhibit distinct profiles along all three Cartesian axes (Fig.~\ref{fig:epsilon}a,b). In agreement with the known anisotropic nature of its excitons~\cite{malo-kaxi13prb}, the absorption onset of GeS is dominated by $z$-polarized, out-of-plane excitations, with only minor contributions from in-plane components, $x$ and $y$, associated with the zigzag and armchair directions, respectively~\cite{arfa+23nanoscale} (Fig.~\ref{fig:epsilon}c, inset). These results agree well with earlier \textit{ab initio} studies performed at an analogous level of theory~\cite{maki-alb06prb}. 

This low-energy anisotropy fades between 5 and 10~eV, where $\textrm{Im}\varepsilon_M$ decreases steeply (Fig.~\ref{fig:epsilon}b) and $\textrm{Re}\varepsilon_M<0$ along all directions in the 4--21~eV interval (Fig.~\ref{fig:epsilon}a), triggering a pronounced bulk plasmon resonance in the loss function (Fig.~\ref{fig:epsilon}c), in agreement with historic EELS assignments ($\sim$18.5~eV)~\cite{veng-buec75pssb,paja+84pssb} and Drude-model predictions~\cite{paja+84pssb}. A secondary loss peak around 30~eV marks transitions from Ge $3d$ semicore states into the unoccupied region~\cite{otto+77prb,tani+90prb,maki-alb06prb}~\cite{sm}. Above 10~eV, the dielectric permittivity flattens out, with the three components converging to the same vanishing value as experimentally recorded by Venghaus and Buchner~\cite{veng-buec75pssb}. 

This dynamic isotropization of the dielectric response openly contradicts Neumann's principle, which requires any physical tensor property to retain the symmetry of the crystal point group~\cite{nye85book}. A detailed inspection of $\textrm{Re}\varepsilon_M$ clears that the principal tensor components cross zero at different energies (Fig.~\ref{fig:epsilon}a, inset): 20.69~eV along $x$, 20.73~eV along $y$, and 20.74~eV along $z$~\cite{sm}. Importantly, these qualitative trends are robust against the inclusion of local field effects, electron-electron correlation, and electron-hole attraction, not explicitly accounted for in these calculations~\cite{gome-carv15prb,arfa+23nanoscale}. This sub-100~meV splitting, which was undetectable with the $\sim$0.5~eV instrumental broadening of 1970s EELS measurements~\cite{veng-buec75pssb,eyma-otto77prb}, reflects an oscillator-strength redistribution into the continuum, while the residual splitting of the ENZ crossings survives as the ultimate electrodynamic fingerprint of orthorhombic symmetry.

\begin{figure*}
    \centering
    \includegraphics[width=0.9\linewidth]{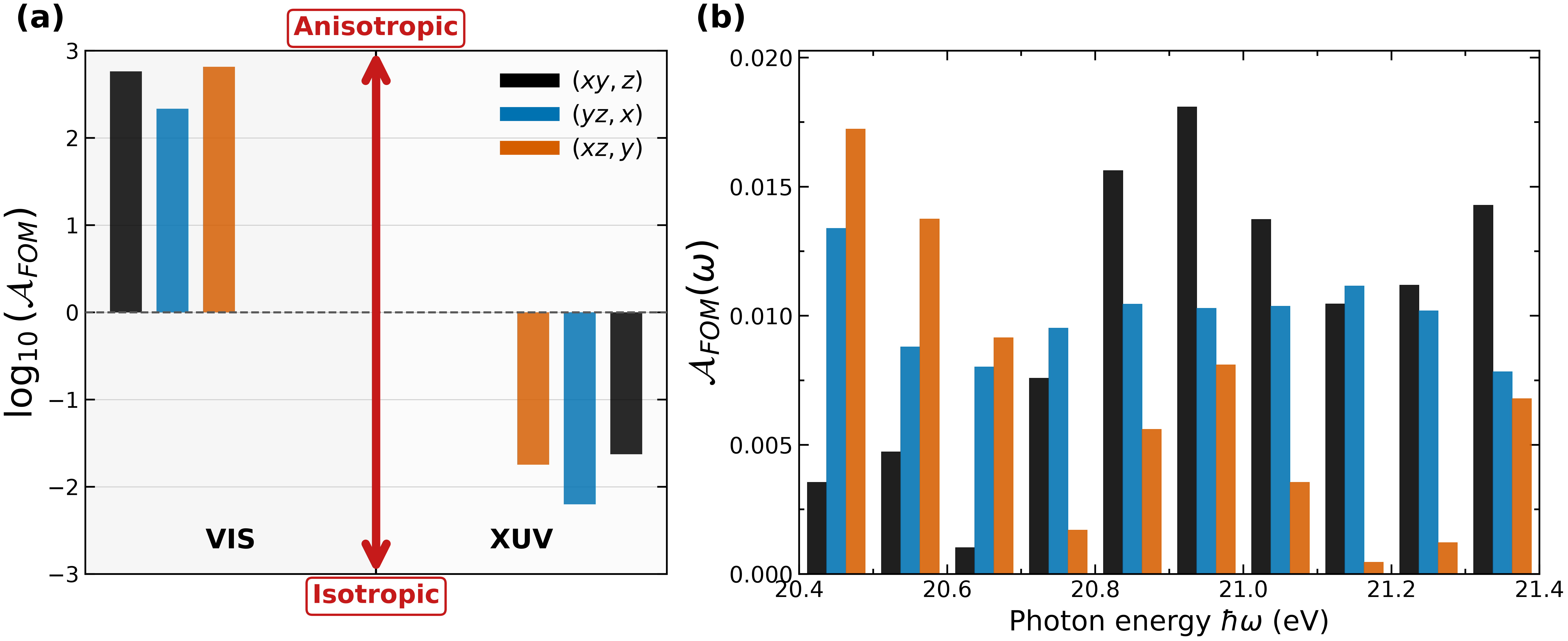}
    \caption{Anisotropic figure of merit, $\mathcal{A}_{\mathrm{FOM}}$, for the three symmetry-inequivalent directional pairs of orthorhombic GeS. \textbf{(a)} Representative values in the visible (VIS) and XUV regimes, obtained by averaging contributions across 0--6~eV and 20--21.5~eV, respectively. \textbf{(b)} Energy-resolved $\mathcal{A}_{\mathrm{FOM}}$ across the ENZ region.}
    \label{fig:AFOM}
\end{figure*}

To quantify the directional character of the dielectric function, we introduce the anisotropic figure of merit (FOM), 
\begin{equation}
    \mathcal{A}_{\mathrm{FOM}} = \dfrac{|\textrm{Re}\varepsilon_M^{\parallel}-\textrm{Re}\varepsilon_M^{\perp}|}{\textrm{Im}\varepsilon_M^{\parallel}-\textrm{Im}\varepsilon_M^{\perp}},
    \label{eq:AFOM}
\end{equation}
which generalizes the conventional ratio of stored-to-dissipated electrical energy ($\mathrm{FOM} = |\mathrm{Re}\,\varepsilon_M|/\mathrm{Im}\,\varepsilon_M$)~\cite{derz-abra96bpasts} to low-symmetry crystals. Here, $\mathcal{A}_{\mathrm{FOM}}$ evaluates the directional variance of the permittivity relative to optical losses across all in-plane ($\parallel$) and out-of-plane ($\perp$) Cartesian projections.

Comparing $\mathcal{A}_{\mathrm{FOM}}$ across visible to XUV frequencies highlights the sharp spectral crossover between these two regimes (Fig.~\ref{fig:AFOM}a). Near the absorption onset, strong exciton polarization yields $\mathcal{A}_{\mathrm{FOM}} \approx 10^2$--$10^3$~\cite{arfa+23nanoscale}. In the XUV region, $\mathcal{A}_{\mathrm{FOM}}$ collapses by 5 orders of magnitude down to $\mathcal{A}_{\mathrm{FOM}} \approx 10^{-2}$. While this steep drop reflects the onset of dynamic optical isotropization, the non-zero magnitude of $\mathcal{A}_{\mathrm{FOM}}$ confirms that a finite directional response survives despite the extreme ENZ compression.

The energy-resolved profile of $\mathcal{A}_{\mathrm{FOM}}$ within the ENZ window (20.4--21.4~eV) reveals pronounced, non-monotonic variations depending on the spatial ansatz (Fig.~\ref{fig:AFOM}b). Below the bulk plasmon threshold (20.4--20.7~eV), anisotropy is maximized when out-of-plane dielectric polarization is assigned to the zigzag direction ($y$-axis), exceeding by a factor of 4 the natural exfoliation geometry [$(xy, z)$]. Above 20.8~eV, the trend inverts, with the maximum of $\mathcal{A}_{\mathrm{FOM}}$ occurring for $z \equiv \perp$. The transition between these regimes coincides with the principal zero-crossing energies, where staggered sign reversals of $\mathrm{Re}\,\varepsilon_M$ modulate the tensorial anisotropy across the compressed ENZ window.

\begin{figure}
    \centering
    \includegraphics[width=0.9\linewidth]{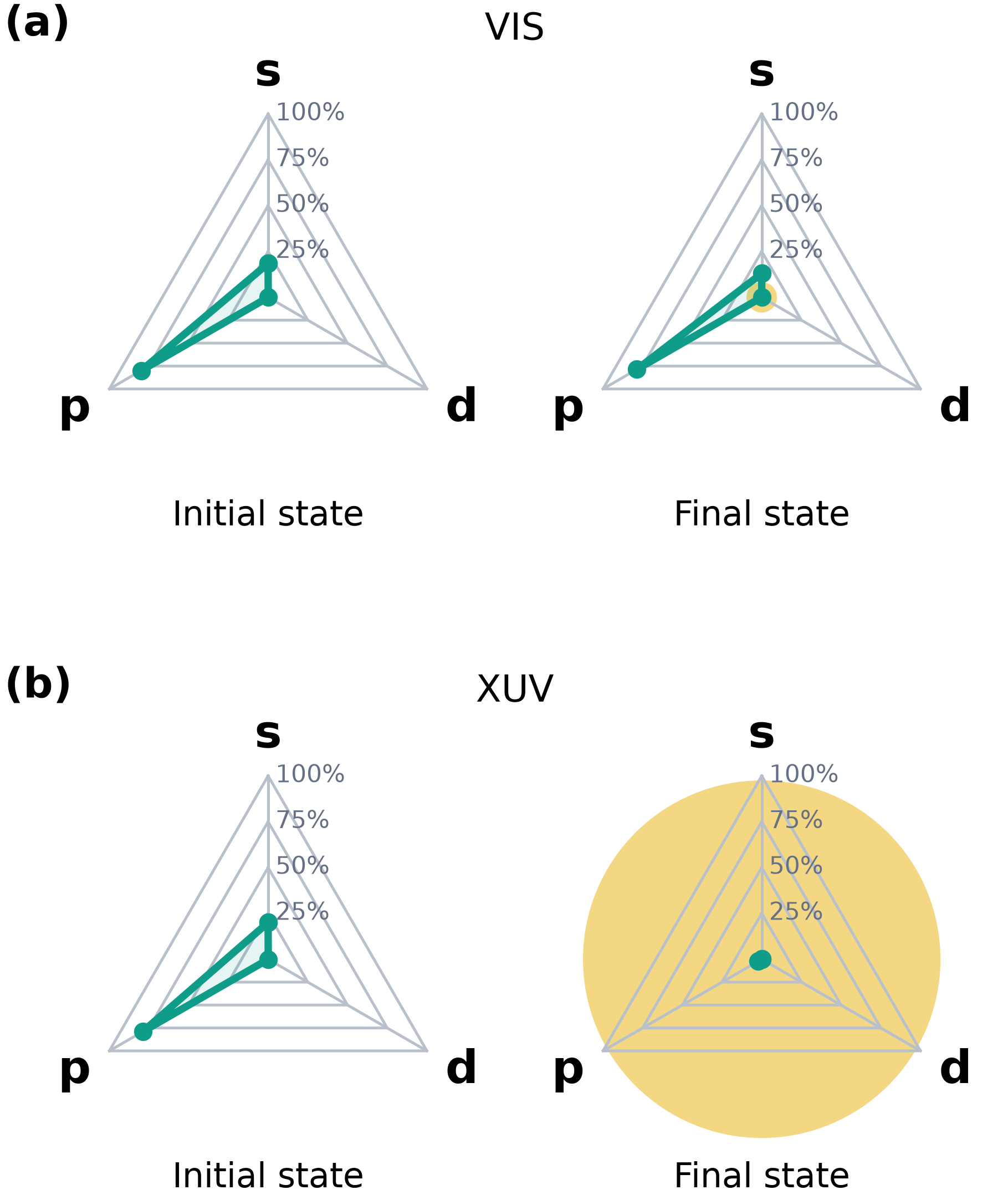}
    \caption{Optically weighted orbital character of the initial and final states involved in \textbf{(a)} visible (0--6~eV) and \textbf{(b)} XUV (20--21~eV) transitions in GeS. Triangular diagrams resolve the projected $s$-, $p$-, and $d$-orbital contributions normalized to the total optical weight. The yellow disk denotes the unresolved continuum fraction outside the atom-centered projection basis.}
    \label{fig:orbitals}
\end{figure}

To uncover the microscopic origin of this dynamic isotropization, we project the optically weighted initial and final states onto localized atomic orbitals (Fig.~\ref{fig:orbitals}). In agreement with the literature~\cite{arfa+23nanoscale}, both initial and final states of visible transitions retain localized character dominated by S-$p$ states partially hybridized with Ge-$s$ orbitals (Fig~\ref{fig:orbitals}a). In the ENZ region (20--21~eV), this picture changes radically (Fig~\ref{fig:orbitals}b). While the initial valence states preserve their localized $p$-$s$ orbital character, the final-state spectral weight collapses out of the localized $s, p, d$ manifold and is overwhelmingly absorbed by the delocalized continuum (yellow disk).

This behavior provides the microscopic link between interband excitations and collective plasma oscillations, longitudinal density oscillations which inherently lack directional polarization. When valence electrons are excited high into the continuum, the high density of free-electron-like final states erases polarization-driven spectral anisotropy. As a result, high-energy interband transitions retain only the directional matrix element weights imparted by the initial valence orbitals. This unpolarized final-state continuum macroscopically drives dynamic optical isotropization, while the persistent initial-state directional memory sustains the sub-$100$~meV ENZ splitting as the ultimate structural fingerprint of the orthorhombic lattice.

\begin{figure*}
    \centering
    \includegraphics[width=0.9\linewidth]{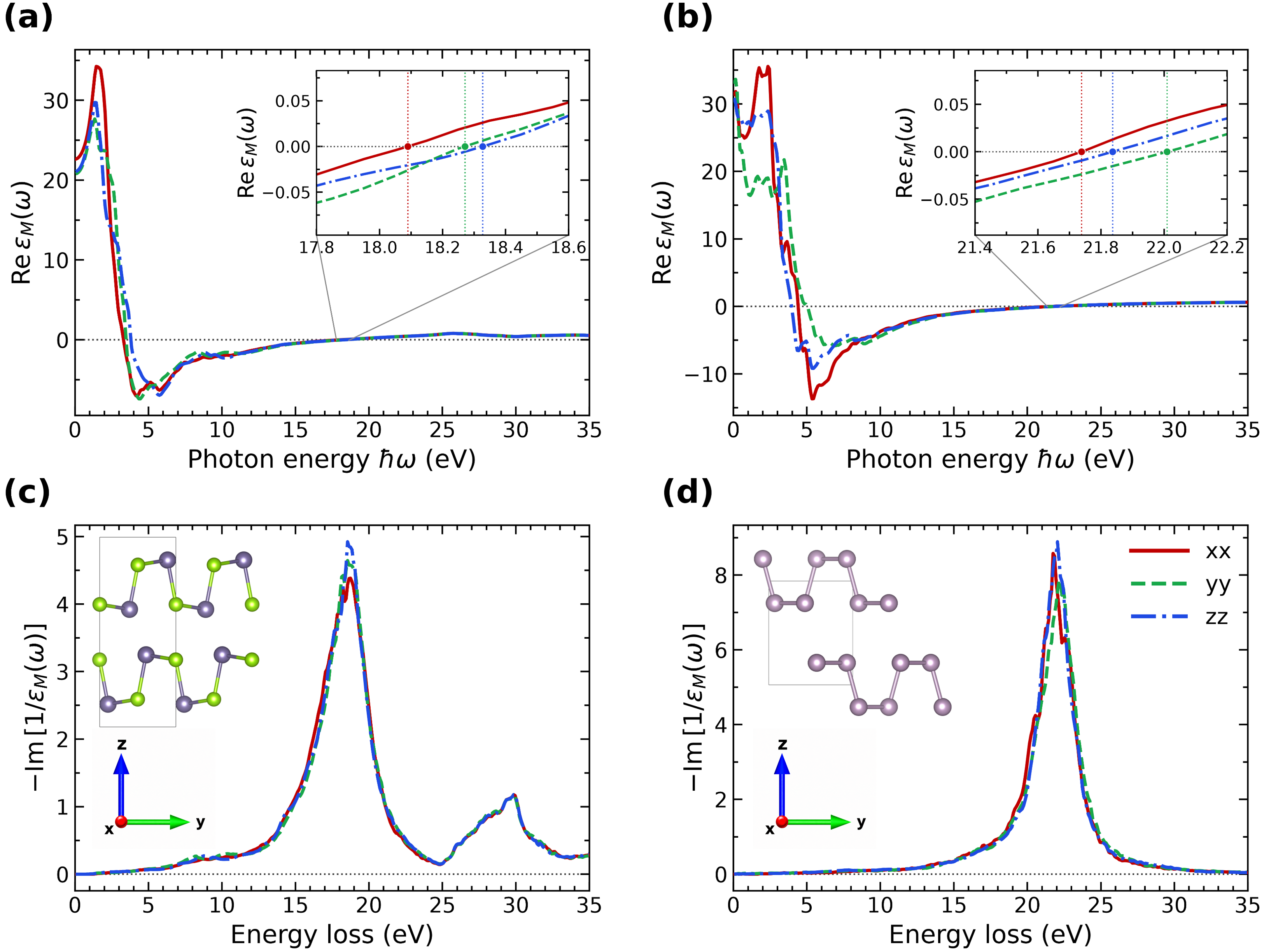}
    \caption{Dielectric response and loss function of orthorhombic GeSe and bP. Real part of the macroscopic dielectric function, $\mathrm{Re}\,\varepsilon_M(\omega)$, along the three principal crystallographic axes of \textbf{(a)} GeSe and \textbf{(b)} bP; the insets highlight polarization-resolved ENZ crossings. Loss function, $-\mathrm{Im}[1/\varepsilon_M(\omega)]$, of \textbf{(c)} GeSe and \textbf{(d)} bP, with their respective crystal structures (Ge, Se, and P atoms in violet, green, and pink, respectively) and crystallographic axes visualized in the insets.}
    \label{fig:GeSe-P}
\end{figure*}

The dynamic isotropization mechanism uncovered for GeS is common to other orthorhombic layered semiconductors with related chemical compositions, such as GeSe and bP. In the UV-visible range, both materials exhibit strong optical anisotropy, with distinct onsets along each principal axis (Figs.~\ref{fig:GeSe-P}a,b). While the dielectric tensor components of GeSe converge above $10$~eV, spectral anisotropy persists in bP up to $\sim$12~eV. This extended directional selectivity stems from its monoelemental $3p$ covalent network, which lacks the polar ionic screening of binary chalcogenides and preserves orientation-dependent oscillator strengths over a wider spectral window. In both GeSe and bP, however, this low-energy anisotropy is absent in the loss function, where the polarization-resolved loss curves collapse onto a single bulk plasmon peak (Figs.~\ref{fig:GeSe-P}c,d), similar to GeS (Fig.~\ref{fig:epsilon}c).

Above 15~eV, the dielectric functions of GeSe and bP flatten into the ENZ regime, crossing zero near 18~eV and 22~eV, respectively (Figs.~\ref{fig:GeSe-P}a,b). As in GeS, high-energy isotropization is only apparent: zooming in on $\mathrm{Re}\,\varepsilon_M$ near the zero-crossings reveals distinct roots along the three Cartesian axes (Figs.~\ref{fig:GeSe-P}a,b, insets). Interestingly, the ENZ spectral window undergoes a systematic decompression across the series, expanding from 50~meV in GeS to $\sim$200~meV in GeSe and $\sim$300~meV in bP. This progression reflects the interplay between orbital polarizability and directional momentum matrix elements~\cite{sm}: replacing the compact S~$3p$ orbitals of GeS with larger and more polarizable Se~$4p$ states in GeSe enhances orbital directionality, whereas the monoelemental $3p$ covalent network of bP eliminates polar screening, maximizing ENZ root splitting in $\mathrm{Re}\,\varepsilon_M$.

At even higher energies, the loss function of GeSe exhibits a secondary peak near 30~eV (Fig.~\ref{fig:GeSe-P}c), originating from Ge-$3d$ semicore transitions into the conduction band. Its absence in bP (Fig.~\ref{fig:GeSe-P}d) provides indirect confirmation of its assignment, as this lighter material lacks occupied $d$ states, providing no additional excitation channels near the bulk plasmon resonance~\cite{sm}.

In summary, we have resolved the five-decade-old XUV-isotropization conundrum in group-IV layered orthorhombic semiconductors. First-principles calculations of the dielectric tensors of GeS, GeSe, and black phosphorus demonstrate that high-energy optical isotropization near the bulk plasmon frequency is an illusion driven by extreme ENZ compression rather than a genuine loss of crystal symmetry. Microscopically, while transitions into the unpolarized final-state continuum suppress macroscopic absorption anisotropy, initial-state orbital memory preserves a distinct splitting of the zero-crossings of $\mathrm{Re}\,\varepsilon_M$ along all three Cartesian axes. Anionic character and polar screening govern the systematic decompression of this ENZ window across the series, expanding from $\sim$50~meV in GeS to $\sim$200~meV in GeSe and $\sim$300~meV in bP.

These results establish that while point-group symmetry dictates the tensorial structure of the electrodynamic response, electronic hybridization determines the energy scale over which principal tensor components converge. Although the sub-100~meV ENZ splitting in GeS remained hidden beneath the $\sim$0.5~eV energy resolution of 1970s instrumentation, modern monochromated EELS~\cite{heil+26um} and high-resolution XUV ellipsometry finally possess the spectral sensitivity required to directly observe these anisotropic features. By proving that crystallographic memory survives deep within the plasmonic regime, this work transforms a half-century experimental blind spot into a foundational design rule for XUV nanophotonics and low-loss anisotropic ENZ materials.

\section*{Acknowledgments}
Computational resources were provided by the High-Performance Computing Center of the Friedrich-Schiller University Jena (clusters ARA and DRACO).

\section*{Data availability}
The data supporting the findings presented in this Letter are openly available on Zenodo~\cite{zenodo_dataset}.

%

\onecolumngrid 
\newpage
\pgfmathtruncatemacro{\totalpages}{\the\pdflastximagepages - 1}
\foreach \x in {1,...,\the\pdflastximagepages} {
    

\section*{Supplementary material}

# SUPPLEMENTAL MATERIAL

# Extreme epsilon-near-zero compression rescues optical anisotropy in orthorhombic layered semiconductors from the extreme ultraviolet void


Domenico Corona

*Institut für Festkörpertheorie und -Optik,*
*Friedrich-Schiller-Universität Jena, 07743 Jena, Germany and*
*European Theoretical Spectroscopy Facility (ETSF)*

Caterina Cocchi

*Institut für Festkörpertheorie und -Optik,*
*Friedrich-Schiller-Universität Jena, 07743 Jena, Germany and*
*Abbe Center of Photonics, Friedrich-Schiller-Universität Jena, 07745 Jena, Germany*

# CONTENTS

# S1. THEORETICAL BACKGROUND

Electronic ground states are determined by solving the Kohn-Sham eigenvalue problem within density-functional theory (DFT) [1, 2]:

$$\hat{h}_{\mathrm{KS}}|\psi_{n\mathbf{k}}\rangle = \varepsilon_{n\mathbf{k}}|\psi_{n\mathbf{k}}\rangle, \tag{1}$$

where $|\psi_{n\mathbf{k}}\rangle$ and $\varepsilon_{n\mathbf{k}}$ denote the Kohn-Sham (KS) wave functions and single-particle energies for band $n$ at wave vector $\mathbf{k}$ in the first Brillouin zone.

Within the adopted independent-particle approximation (IPA), the imaginary part of the macroscopic dielectric tensor along the principal Cartesian axis $i \in \{x, y, z\}$ is computed as:

$$\mathrm{Im}\varepsilon_{ii}(E) = \frac{4\pi^2 e^2 \hbar^2}{\Omega\, m^2} \sum_{\mathbf{k}} w_{\mathbf{k}} \sum_{v,c} \frac{|\langle \psi_{c\mathbf{k}}|\hat{p}_i|\psi_{v\mathbf{k}}\rangle|^2}{(E_{c\mathbf{k}} - E_{v\mathbf{k}})^2}\, \delta\left(E_{c\mathbf{k}} - E_{v\mathbf{k}} - E\right), \tag{2}$$

where $\Omega$ is the unit cell volume, $w_{\mathbf{k}}$ is the Brillouin-zone weighting factor, $\hat{p}_i$ is the momentum operator along axis $i$, and $v$ and $c$ index occupied valence and unoccupied conduction bands, respectively. The real part of the dielectric tensor is obtained via the Kramers-Kronig transformations, and the corresponding directionally resolved loss function is evaluated as:

$$\mathcal{L}_i(\omega) = -\mathrm{Im}\left[\frac{1}{\varepsilon_{ii}(\omega)}\right]. \tag{3}$$

## A. Löwdin-Orthogonalized Orbital Weights

To assign localized atomic orbital character to the delocalized Bloch wave functions $|\psi_{n\mathbf{k}}\rangle$, we project onto Löwdin-orthogonalized atomic orbitals. Given a set of non-orthogonal atomic basis functions $|\phi_{\alpha\mathbf{k}}\rangle$ with overlap matrix $O_{\alpha\beta}(\mathbf{k}) = \langle\phi_{\alpha\mathbf{k}}|S|\phi_{\beta\mathbf{k}}\rangle$, the Löwdin-orthogonalized atomic orbitals $|\phi_{\alpha\mathbf{k}}^{\mathrm{orth}}\rangle$ are constructed via:

$$|\phi_{\alpha\mathbf{k}}^{\mathrm{orth}}\rangle = \sum_{\beta} |\phi_{\beta\mathbf{k}}\rangle \left[\mathbf{O}^{-1/2}(\mathbf{k})\right]_{\beta\alpha}. \tag{4}$$

The projection weight $P_{\alpha n\mathbf{k}}$ representing the orbital probability of finding an electron in state $|\psi_{n\mathbf{k}}\rangle$ within atomic orbital $\alpha$ is defined as:

$$P_{\alpha n\mathbf{k}} = \left|\langle\phi_{\alpha\mathbf{k}}^{\mathrm{orth}}|\psi_{n\mathbf{k}}\rangle\right|^2. \tag{5}$$

## B. Optically Weighted Initial and Final Orbital Projections

For a specified photon-energy window and light polarization along Cartesian axis $i$, the momentum-matrix-weighted transition strength between a fully occupied valence state $|v\mathbf{k}\rangle$ and an initially empty conduction state $|c\mathbf{k}\rangle$ is:

$$\mathcal{W}^{i}_{v\to c}(\mathbf{k}, E) = \frac{|\langle \psi_{c\mathbf{k}}|\hat{p}_i|\psi_{v\mathbf{k}}\rangle|^2}{(E_{c\mathbf{k}} - E_{v\mathbf{k}})^2}\, \delta\left(E_{c\mathbf{k}} - E_{v\mathbf{k}} - E\right). \tag{6}$$

The optically weighted initial ($\mathcal{P}^{l}_{i,\text{init}}$) and final ($\mathcal{P}^{l}_{i,\text{final}}$) orbital fractions for a given angular-momentum channel $l \in \{s, p, d\}$, integrated over energy window $\Delta E = E_B - E_A$, are given by:

$$\mathcal{P}^{l}_{i,\text{init}}(\Delta E) = \frac{\int_{E_A}^{E_B} dE \sum_{v,c,\mathbf{k}} w_{\mathbf{k}}\, \mathcal{W}^{i}_{v\to c}(\mathbf{k}, E) \sum_{\alpha \in l} P_{\alpha v\mathbf{k}}}{\int_{E_A}^{E_B} dE \sum_{v,c,\mathbf{k}} w_{\mathbf{k}}\, \mathcal{W}^{i}_{v\to c}(\mathbf{k}, E)}, \tag{7}$$

$$\mathcal{P}^{l}_{i,\text{final}}(\Delta E) = \frac{\int_{E_A}^{E_B} dE \sum_{v,c,\mathbf{k}} w_{\mathbf{k}}\, \mathcal{W}^{i}_{v\to c}(\mathbf{k}, E) \sum_{\alpha \in l} P_{\alpha c\mathbf{k}}}{\int_{E_A}^{E_B} dE \sum_{v,c,\mathbf{k}} w_{\mathbf{k}}\, \mathcal{W}^{i}_{v\to c}(\mathbf{k}, E)}. \tag{8}$$

## C. Unresolved Continuum Fraction

When transitions occur into high-lying delocalized conduction states, a significant portion of the final-state wave function falls outside the localized atom-centered projection manifold $\sum_{l\in\{s,p,d\}} P_{lc\mathbf{k}} < 1$. The polarization-averaged unresolved continuum fraction $\mathcal{U}(\Delta E)$ is defined as:

$$\mathcal{U}(\Delta E) = 1 - \frac{1}{3} \sum_{i\in\{x,y,z\}} \sum_{l\in\{s,p,d\}} \mathcal{P}^{l}_{i,\text{final}}(\Delta E). \tag{9}$$

In the triangular orbital diagrams (Figs. S11–S14), $\mathcal{P}^{l}_{i,\text{init}}$ and $\mathcal{P}^{l}_{i,\text{final}}$ are plotted as radial vertex coordinates for each polarization channel $(x, y, z)$, while $\mathcal{U}(\Delta E)$ is represented by the radius of the central yellow background disk.

The spectral maps of the anisotropic figure of merit ($\mathcal{A}_{\text{FOM}}$) provide a comprehensive view of how directional optical anisotropy and dissipation evolve across photon energies in bulk orthorhombic GeS, GeSe, and black phosphorus (bP). To enable a direct quantitative comparison across all three materials, a common logarithmic color scale ($\log_{10} \mathcal{A}_{\text{FOM}}$) is used for the three symmetry-inequivalent directional pairs: $(xy, z)$, $(yz, x)$, and $(xz, y)$.

# S2. COMPUTATIONAL DETAILS

The DFT calculations presented in this work were performed using the plane-wave, pseudopotential code Quantum ESPRESSO [3]. The Perdew-Burke-Ernzerhof generalized-gradient approximation revised for solids (PBEsol) [4] was adopted in conjunction with the semi-empirical long-range dispersion correction scheme Grimme D3 [5] for the exchange-correlation potential.

Initial crystal geometries were taken from the Materials Project database [6] under identifiers `mp-2242` (GeS), `mp-700` (GeSe), and `mp-157` (black phosophorus, bP). Structural optimization was performed preserving their orthorhombic crystal symmetries until residual interatomic forces were converged to a threshold of $10^{-3}$ Ry/bohr. Electronic-structure calculations were carried out on simulation cells containing 8 atoms for GeS and GeSe and 4 atoms for bP. Electron-ion interactions were described using norm-conserving pseudopotentials generated consistently with the PBEsol exchange-correlation functional [7]. Fully relativistic pseudopotentials implementing the noncollinear spin formalism were employed for GeS and GeSe, while bulk phosphorus (bP) was treated with a scalar-relativistic pseudopotential without explicit spin-orbit coupling. KS wave functions were expanded in a plane-wave basis set with a kinetic-energy cutoff of 150 Ry, consistently applied across all three compounds.

Brillouin-zone integrations during self-consistent-field (SCF) iterations were carried out using unshifted Monkhorst-Pack meshes [8] of $12 \times 10 \times 4$ points for GeS and GeSe, and $14 \times 10 \times 8$ for bP. Electronic occupations were treated using the Marzari-Vanderbilt cold-smearing scheme [9] with a smearing width of 0.001 Ry. SCF calculations were converged to an electronic energy threshold of $10^{-9}$ Ry. Charge-density mixing was performed within the local Thomas-Fermi scheme employing a mixing parameter of 0.6.

To sample the extended manifold of unoccupied states required for high-energy optical analysis, non-SCF calculations were performed with 500 Kohn-Sham bands for GeS and GeSe, and 400 bands for bP, sampling the Brillouin zone on a dense $20 \times 20 \times 20$ $k$-mesh. The frequency-dependent dielectric response was evaluated over the photon-energy range 0–35 eV (energy resolution of 0.1 eV) within the IPA. $k$-point sampling was converged up to $< 10$ meV in the XUV roots of $\mathrm{Re}\varepsilon_M$, to exclude discretization artifacts from these results.

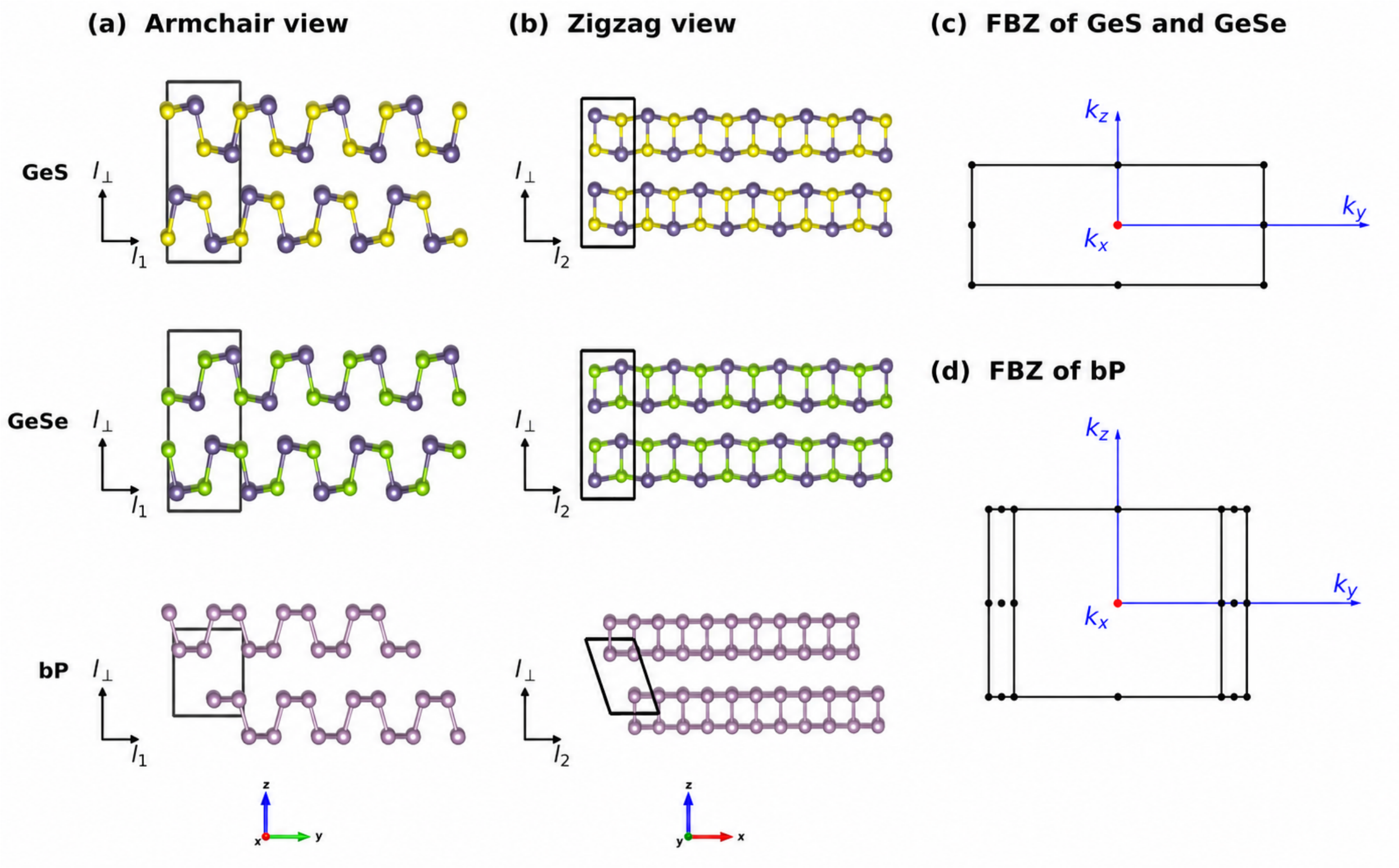


FIG. S1. Crystal structures and first Brillouin zones of bulk orthorhombic GeS, GeSe, and black phosphorus (bP) along their (a) armchair and (b) zigzag directions, resolving the layer puckering in the $yz$ and $xz$ planes, respectively; the stacking direction is $z$ across all views. First Brillouin zones (FBZ) of (c) GeS/GeSe (schematically represented by a common outline) and (d) bP projected onto the $k_y$–$k_z$ plane, with the red dot marking the $\Gamma$-point.

## S3. STRUCTURAL PROPERTIES

Bulk GeS, GeSe, and bP share a puckered layer geometry with distinct armchair and zigzag configurations (Fig. S1). We use the two inequivalent in-plane repeats, $l_1 > l_2$, and the stacking repeat, $l_\perp$, to compare their structures (Table S1). This convention matters for GeS: the stacking direction is the first crystallographic axis in Makinistian and Albanesi [10], the third in Gomes and Carvalho [11], and the third in our simulation cell. The eight-atom GeS and GeSe cells have orthogonal lattice vectors. For bP, the four-atom primitive cell represents a centered orthorhombic lattice.

Replacing S with Se expands the cell volume by 16.0%, from 155.52 $\text{Å}^3$ in GeS to 180.36 $\text{Å}^3$ in GeSe, as well as the local coordination. Each Ge atom in GeS has two S neighbors at

TABLE S1. Lattice parameters (in Å) of the considered orthorhombic crystals.

| Crystal | Source | $l_1$ | $l_2$ | $l_\perp$ |
| --- | --- | --- | --- | --- |
| GeS | This work | 4.156 | 3.649 | 10.254 |
| | Ref. [10] | 4.297 | 3.641 | 10.470 |
| | Ref. [11] | 4.40 | 3.68 | 10.81 |
| GeSe | This work | 4.341 | 3.850 | 10.790 |
| | Ref. [11] | 4.45 | 3.91 | 11.31 |
| bP | This work | 4.124 | 3.325 | 10.212 |
| | Ref. [11] | 4.57 | 3.51 | 11.69 |

2.439 Å and a third at 2.445 Å, closely bracketing the 2.441 Å Ge–S distance reported by Makinistian and Albanesi [10]. In GeSe, the corresponding shell comprises one neighbor at 2.570 Å and two at 2.578 Å, in agreement with the findings by Gomes and Carvalho [11].

## S4. ELECTRONIC PROPERTIES

The calculated band structures and orbital-projected densities of states (pDOS) reveal a systematic evolution of the electronic properties across GeS, GeSe, and bP. Their common layered geometry accommodates distinct band-edge separations and orbital compositions, together with pronounced variations in dispersion along the sampled crystallographic directions.

### A. GeS

GeS exhibits an indirect band gap connecting a valence-band maximum along $\Gamma$-Y to a conduction-band minimum at $\Gamma$ (Fig. S2). The smallest direct gap predicted by DFT (1.02 eV) occurs at $\Gamma$. This arrangement is consistent with the competition between zone-center and off-center valence maxima identified in Ref. [10] where the semilocal all-electron calculations yielded a direct $\Gamma$-point gap of 1.12 eV. The relevant agreement concerns the band-edge topology and the proximity of competing extrema. The hybrid-functional results of Ref. [11] provide a complementary reference; their detailed bulk GeS discussion gives an

indirect HSE06 gap of 1.81 eV and a direct gap at $\Gamma$ of 1.83 eV. These values illustrate both the persistence of the indirect-direct competition and the substantial dependence of the gap magnitude on the level of theory. The occupied and unoccupied states therefore display a redistribution of the dominant atomic contributions across the gap, while retaining mixed orbital character. Specifically, the uppermost valence manifold is predominantly S-$p$-derived, with appreciable Ge-$p$ weight and a finite Ge-$s$ contribution near the valence edge, while the low-lying conduction manifold is dominated by Ge-$p$ states, accompanied by S-$p$ admixture (Fig. S3). This decomposition agrees qualitatively with the all-electron analysis of Ref. [10].

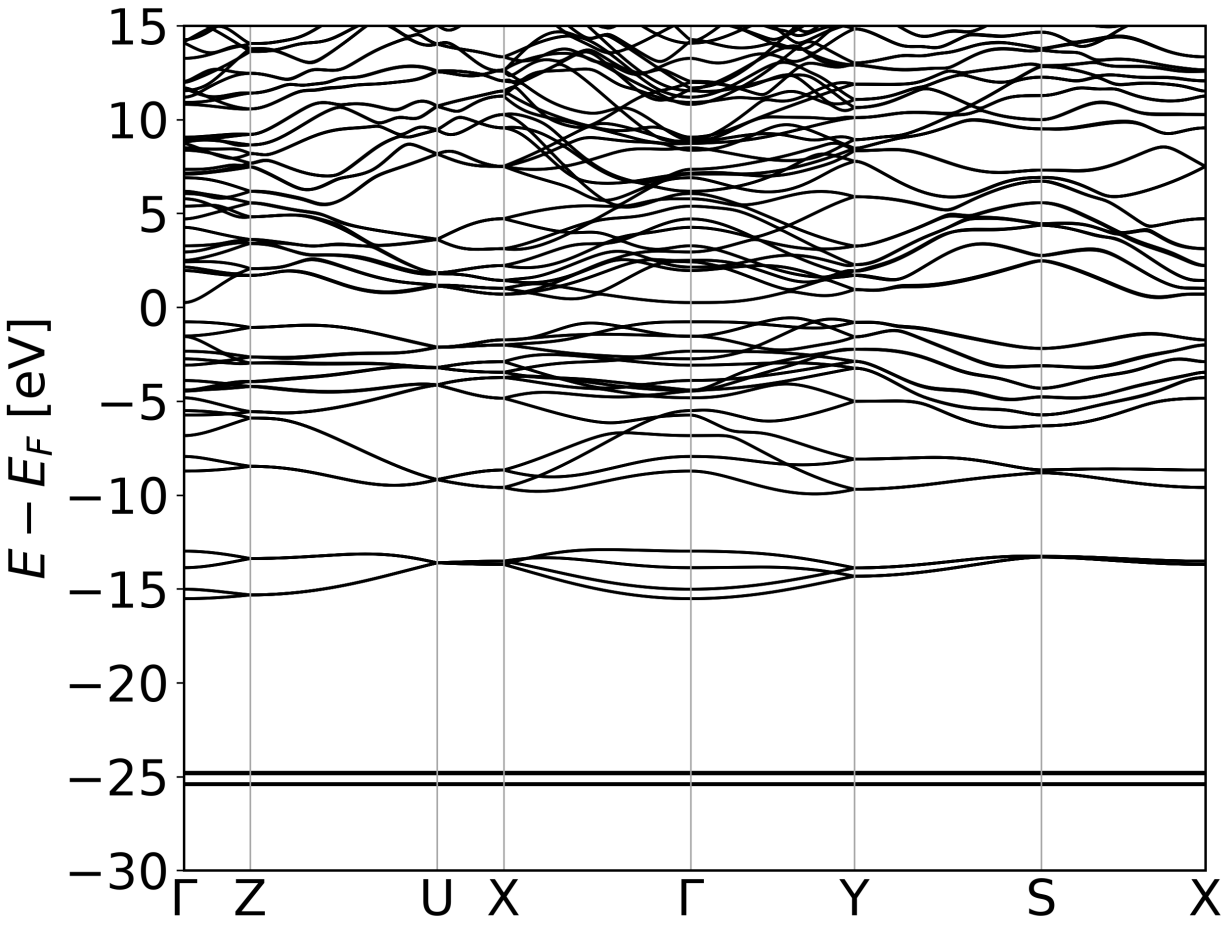


FIG. S2. Electronic band structure of orthorhombic GeS including spin-orbit coupling along the high-symmetry path $\Gamma$-Z-U-X-$\Gamma$-Y-S-X. Energies are referenced to the Fermi level ($E_F$).

## B. GeSe

In GeSe, the valence-band maximum remains along the $\Gamma$-Y path, with the conduction-band minimum at $\Gamma$, hosting also the smallest direct band-gap (Fig. S4). According to our DFT predictions, its amplitude is 0.73 eV, *i.e.*, 0.29 eV smaller than in GeS, despite a similar energetic offset between the valence maximum and the valence edge at $\Gamma$. The sulfur-to-selenium reduction in the band-edge energy scale is consistent with the broader trend reported by Ref. [11]; their bulk fundamental gaps decrease from 1.24 to 0.59 eV at the PBE level and from 1.81 to 1.07 eV at the HSE06 level. This correspondence accompanies the broadly similar dispersions of the two monochalcogenides. Their orbital hierarchy is likewise preserved, with Se-$p$ states providing the largest contribution to the upper va-

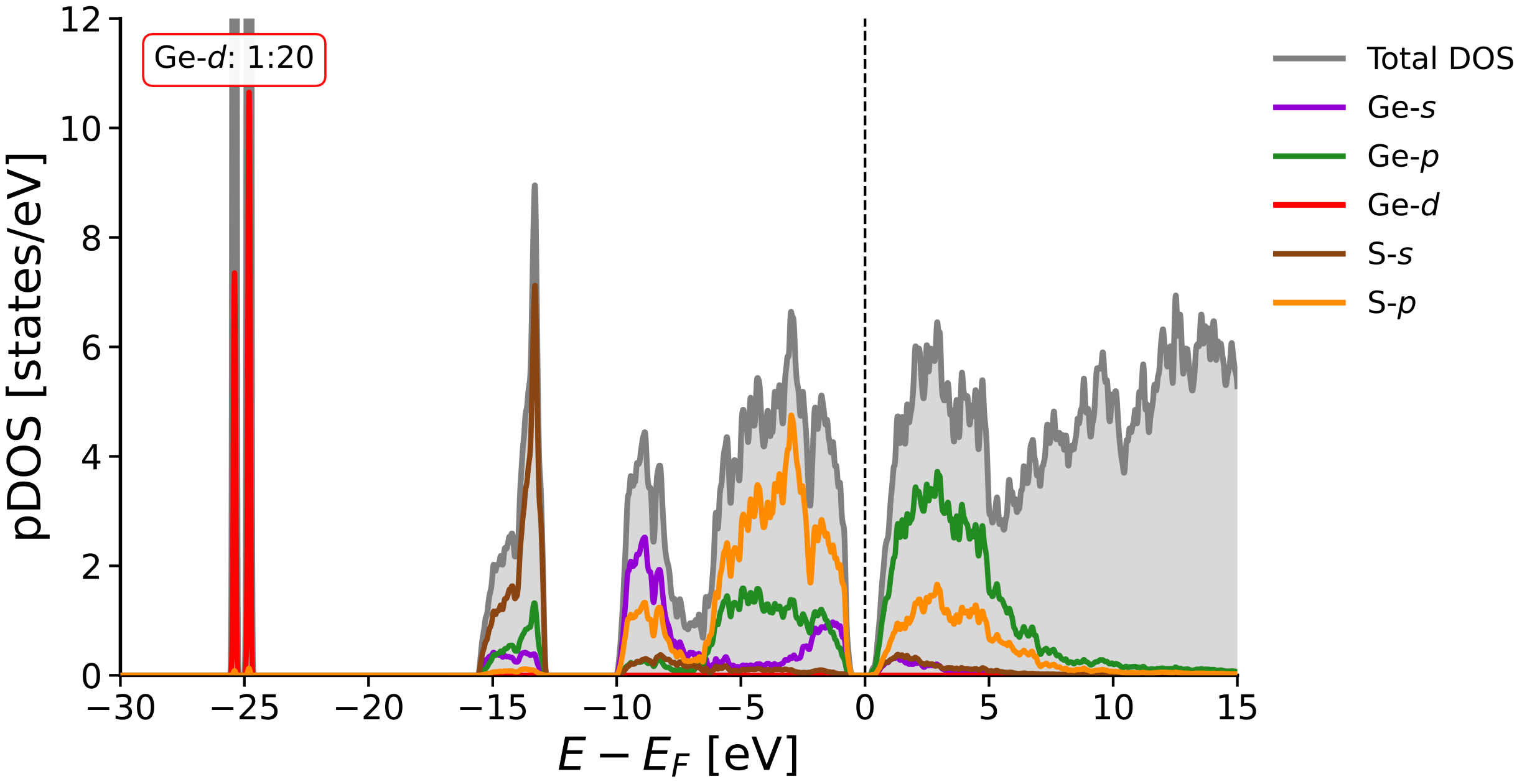


FIG. S3. Orbital-resolved electronic density of states (pDOS) of orthorhombic GeS. The gray shaded area denotes the total DOS, while colored curves show the Ge-*s*, Ge-*p*, Ge-*d*, S-*s*, and S-*p* contributions, summed over all atoms of each species. Energies are referenced to the Fermi level ($E_F$), indicated by the vertical dashed line.

lence manifold and Ge-*p* states dominating the low-lying conduction region (Fig. S5). Both monochalcogenides exhibit a Ge-*s*-dominated region approximately between $-10$ and $-7$ eV, and a deeper chalcogen-*s*-dominated region between approximately $-16$ and $-12$ eV. These contributions account for the prominent structures in the occupied DOS and complement the predominantly *p*-derived upper valence manifold. A further, well-separated group of bands occurs near $-25$ eV in both compounds. Its weak dispersion across the sampled paths coincides with the sharp Ge-*d* peaks in the projected DOS, identifying a deeply bound Ge-*d* manifold. The Ge-*d* contribution is displayed at a scale of 1:20, which must be taken into account when comparing its peak intensity with those of the other orbital channels.

## C. Black phosphorus

Black phosphorus exhibits a substantially smaller separation between its nominal valence and conduction manifolds (Fig. S6). The smallest direct band gap predicted by DFT amounts to 0.02 eV and is found at Z. Gomes and Carvalho report a similarly small bulk

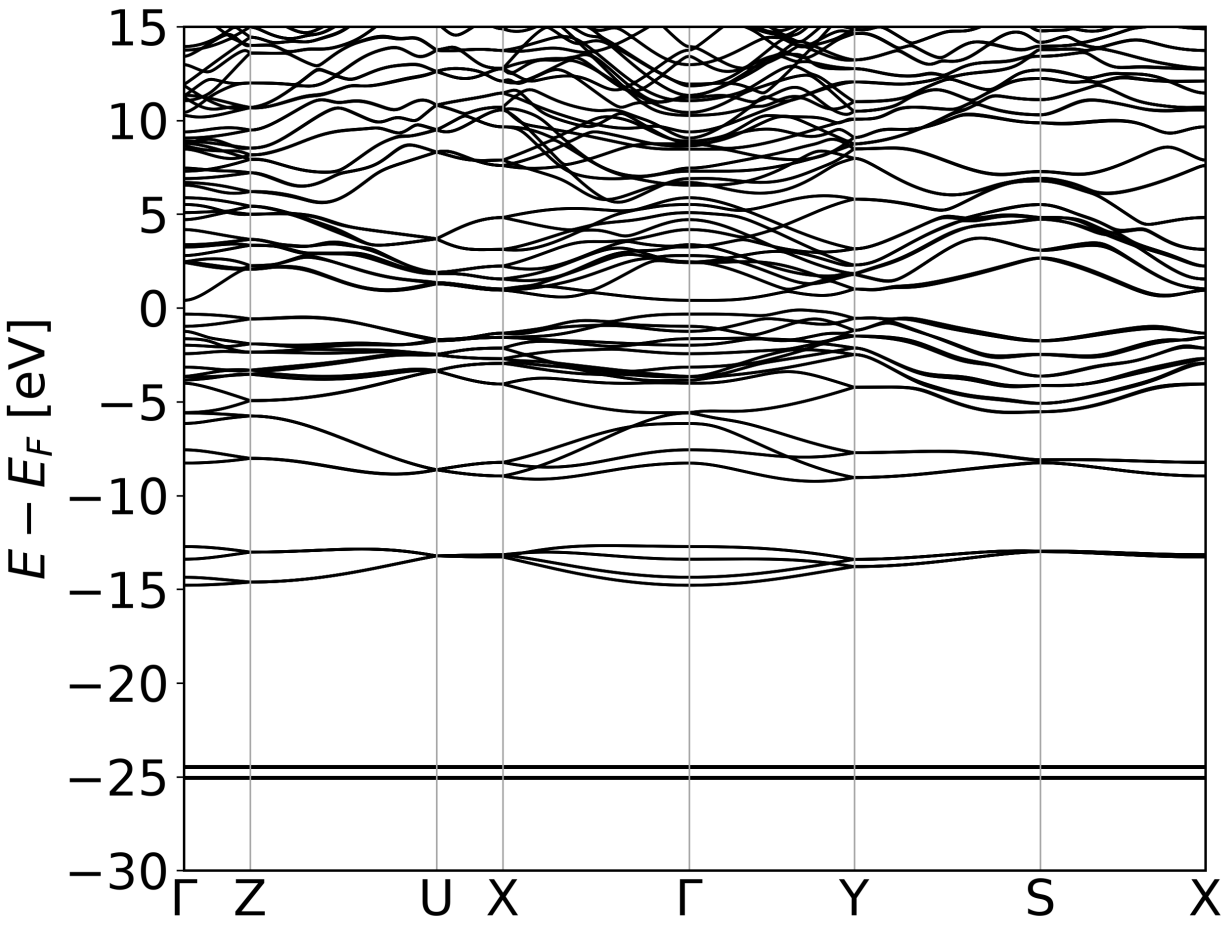


FIG. S4. Electronic band structure of orthorhombic GeSe including spin–orbit coupling along the high-symmetry path Γ-Z-U-X-Γ-Y-S-X. Energies are referenced to the Fermi level ($E_F$).

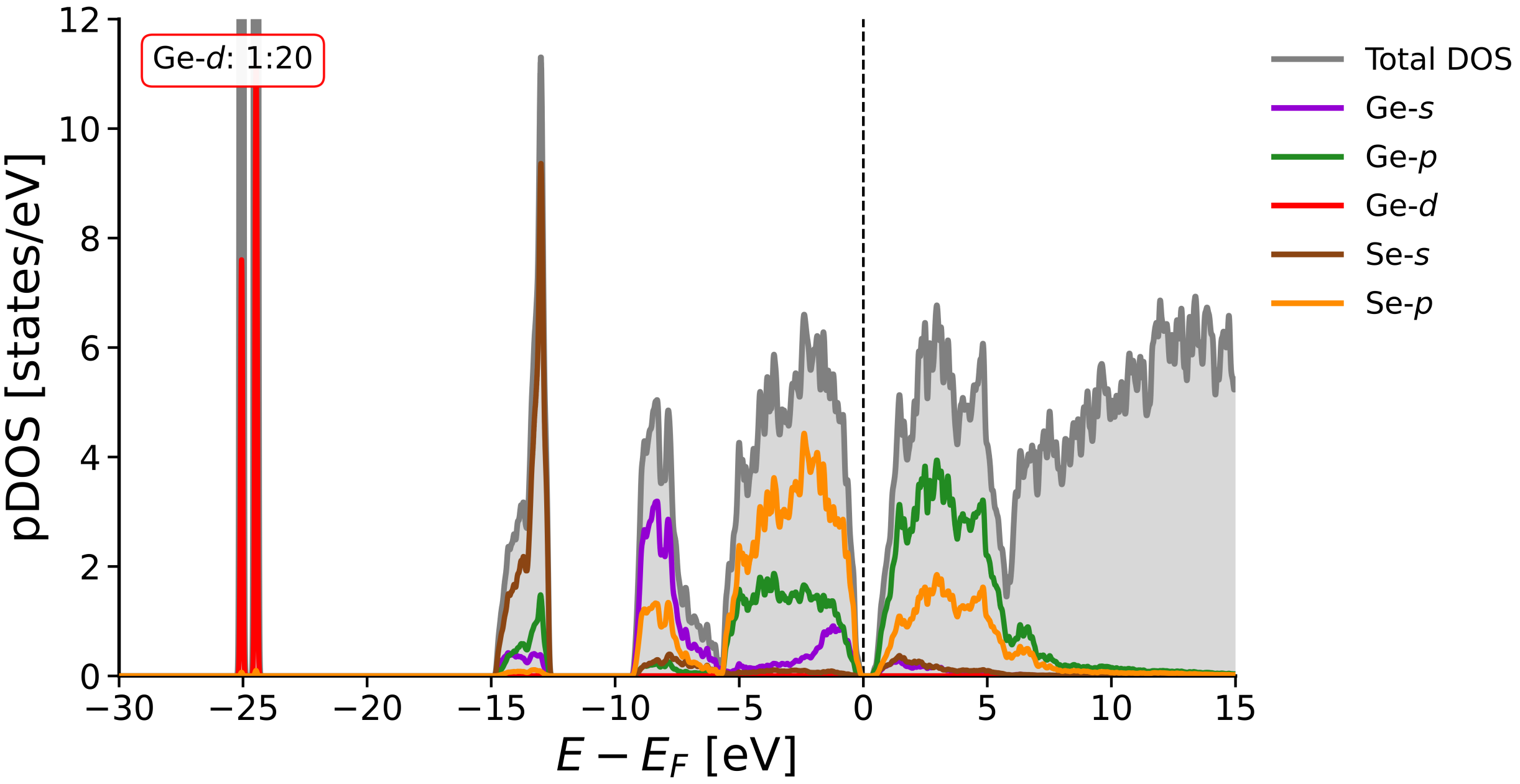


FIG. S5. Orbital-resolved electronic density of states (pDOS) of orthorhombic GeSe. The gray shaded area denotes the total DOS, while colored curves show the Ge-*s*, Ge-*p*, Ge-*d*, Se-*s*, and Se-*p* contributions, summed over all atoms of each species. Energies are referenced to the Fermi level ($E_F$), indicated by the vertical dashed line.

semilocal gap of 0.07 eV, compared with an HSE06 value of 0.39 eV and an experimental reference of approximately 0.33 eV compiled in their Table II [11]. The present result

is therefore consistent with a strongly underestimated semilocal gap in bP. In contrast to the binary compounds GeS and GeSe, in bP, P-$p$ states dominate both the upper valence manifold and the low-lying conduction region, whereas P-$s$ contributions become prominent at greater binding energies (Fig. S7). The occupied spectrum extends approximately from $-16$ eV to the vicinity of the Fermi energy, with the evolution from stronger $s$-character at deeper energies to predominantly $p$-states near the band edges.

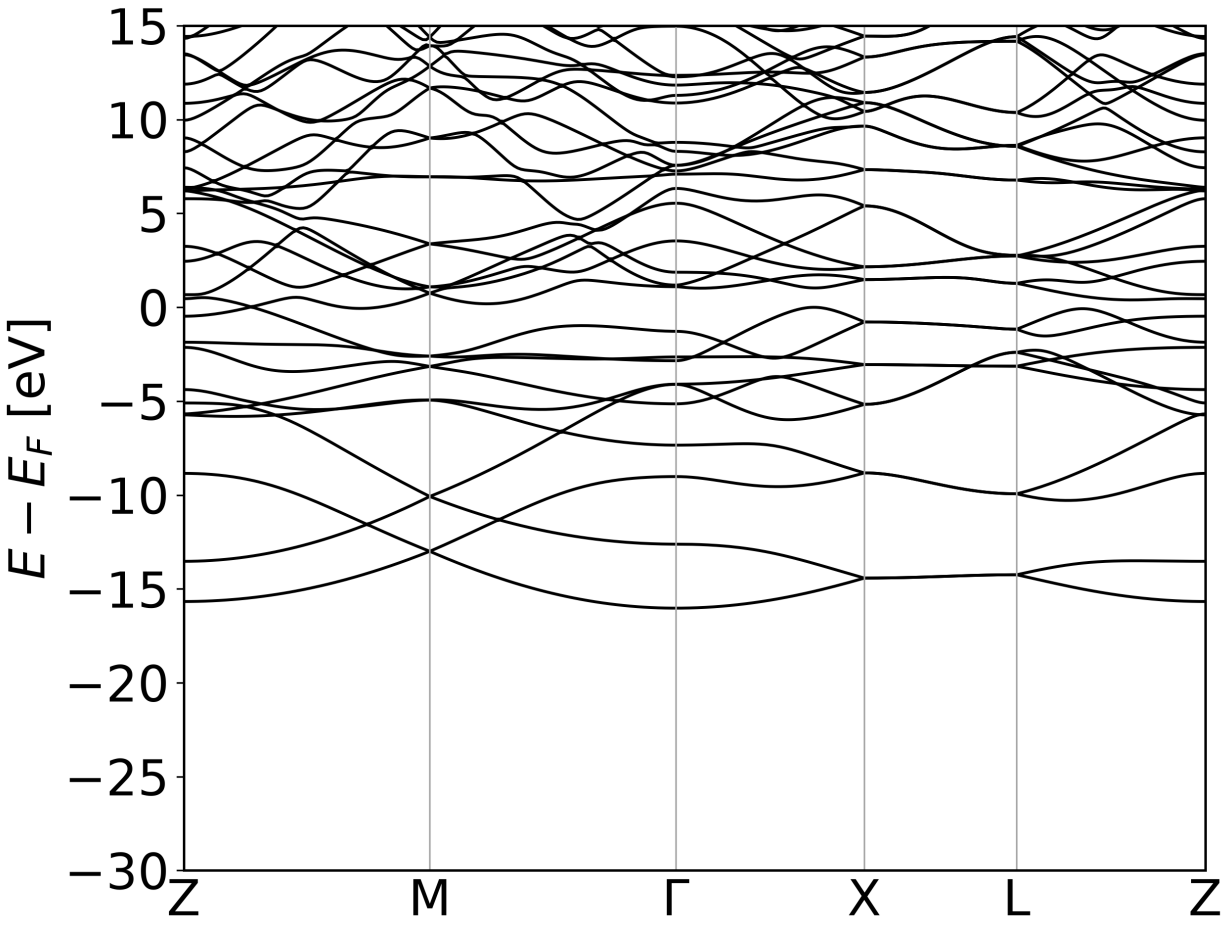


FIG. S6. Electronic band structure of orthorhombic bP along the high-symmetry path Z-M-Γ-X-L-Z. Energies are referenced to the Fermi level ($E_F$).

## S5. SUMMARY OF EPSILON-NEAR-ZERO ENERGETICS

To provide a consolidated quantitative benchmark across the investigated orthorhombic semiconductors, Table S2 summarizes the principal epsilon-near-zero (ENZ) zero-crossing energies ($\mathrm{Re}\,\varepsilon_M = 0$), the total ENZ window energetic span ($\Delta E_{\mathrm{ENZ}}$), the calculated bulk plasmon resonance energies ($\hbar\omega_p^{\mathrm{calc}}$), and the corresponding experimental electron energy-loss spectroscopy (EELS) values reported in the literature.

## S6. ADDITIONAL DETAILS ON THE ANISOTROPIC FIGURE OF MERIT

To uncover the microscopic mechanism driving dynamic optical isotropization, we evaluate the optically weighted orbital character of the initial and final states participating in

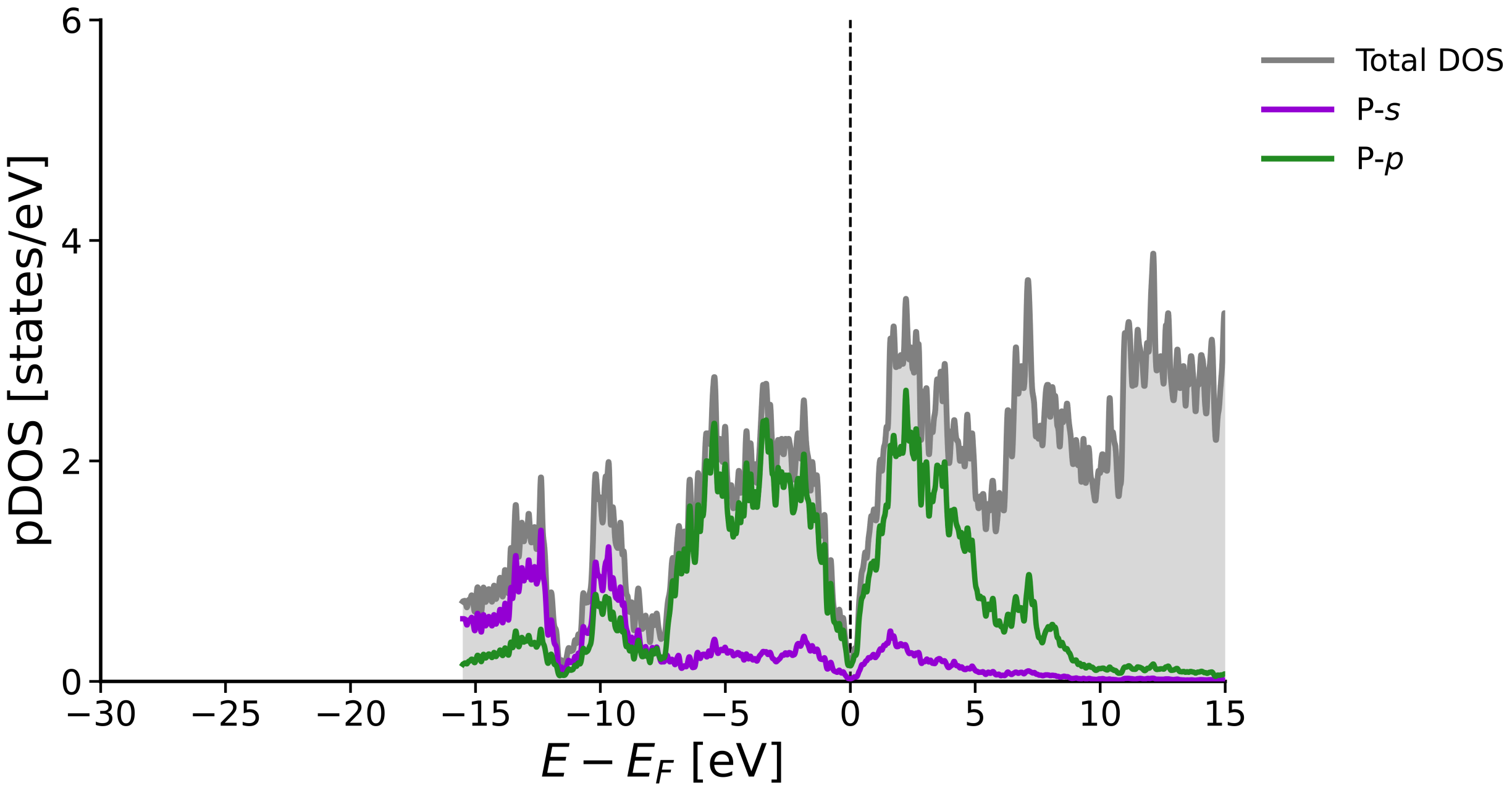


FIG. S7. Orbital-resolved electronic density of states (pDOS) of orthorhombic bP. The gray shaded area denotes the total DOS, while purple and green curves show the P-*s* and P-*p* contributions, respectively, summed over all atoms. Energies are referenced to the Fermi level ($E_F$), indicated by the vertical dashed line.

TABLE S2. Summary of calculated directional zero-crossing energies ($E^x_{\text{ENZ}}, E^y_{\text{ENZ}}, E^z_{\text{ENZ}}$), total ENZ energetic splitting ($\Delta E_{\text{ENZ}}$), theoretical bulk plasmon loss-peak positions ($\hbar\omega_p^{\text{calc}}$), and historical experimental EELS plasmon energies ($\hbar\omega_p^{\text{exp}}$) for bulk orthorhombic GeS, GeSe, and black phosphorus (bP).

| Material | $E^x_{\text{ENZ}}$ (eV) | $E^y_{\text{ENZ}}$ (eV) | $E^z_{\text{ENZ}}$ (eV) | $\Delta E_{\text{ENZ}}$ (meV)[a] | $\hbar\omega_p^{\text{calc}}$ (eV)[b] | $\hbar\omega_p^{\text{exp}}$ (eV)[c] |
| --- | --- | --- | --- | --- | --- | --- |
| GeS | 20.69 | 20.73 | 20.74 | 50 | 20.7 | 18.45 |
| GeSe | 18.09 | 18.27 | 18.33 | 240 | 18.3 | 17.20 |
| bP | 21.74 | 21.84 | 22.01 | 270 | 22.0 | N/A |

[a] Defined as $\Delta E_{\text{ENZ}} = \max_i(E^i_{\text{ENZ}}) - \min_i(E^i_{\text{ENZ}})$ across Cartesian axes $i \in \{x, y, z\}$.

[b] Evaluated from the primary maximum of the polarization-averaged loss function.

[c] Ref. [12]

optical transitions. This formalism weights the atomic-orbital character of each state by the directionally resolved optical transition probability.

## A. GeS

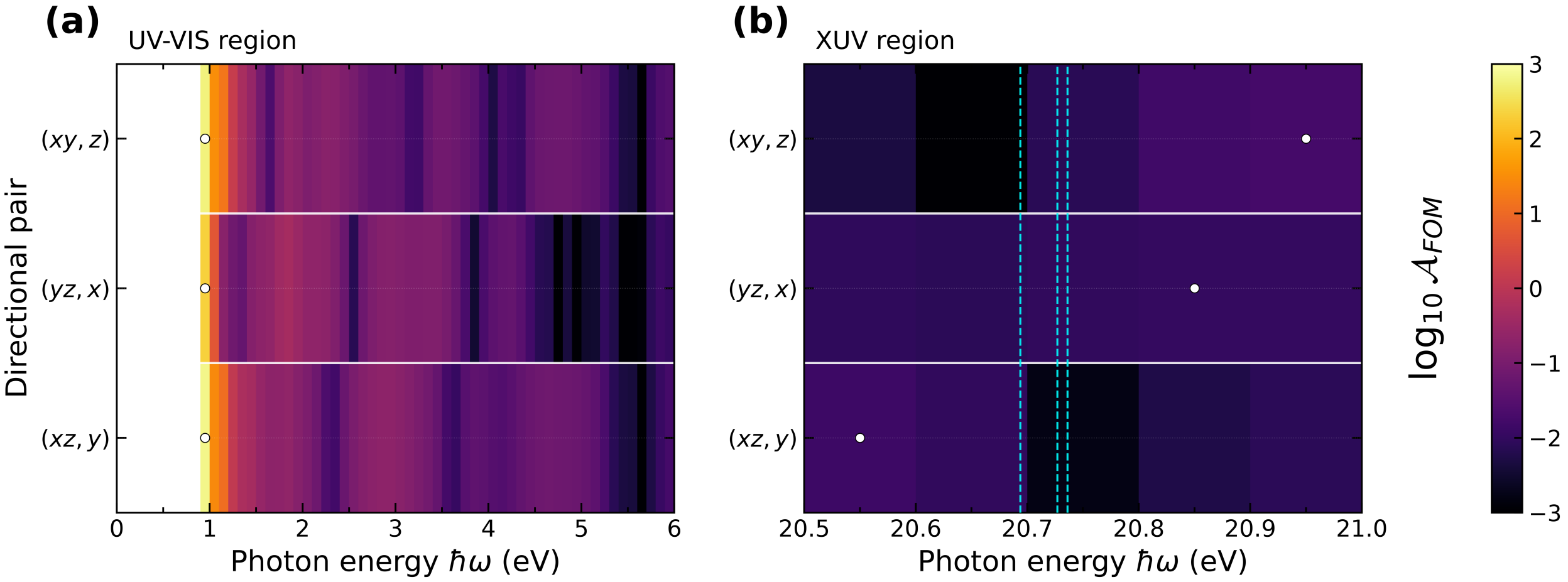


FIG. S8. Spectral and directional dependence of the anisotropy figure of merit ($\mathcal{A}_{\text{FOM}}$) in orthorhombic GeS: (a) UV-VIS and (b) XUV region. The color scale represents $\log_{10} \mathcal{A}_{\text{FOM}}$ for the directional pairs $(xy, z)$, $(yz, x)$, and $(xz, y)$. White circles mark the maximum of each directional response within the displayed energy window. Cyan dashed segments in (b) indicate the epsilon-near-zero crossings.

In bulk orthorhombic GeS, the low-energy optical response [Fig. S8(a)] is characterized by a strong enhancement below 1 eV across all three directional pairs, with peak values of $\mathcal{A}_{\text{FOM}} \sim 10^2$–$10^3$ ($\log_{10} \mathcal{A}_{\text{FOM}} \sim 2$–$3$) near the fundamental absorption edge. Above 1 eV, $\mathcal{A}_{\text{FOM}}$ decays rapidly with increasing photon energy, yet retains rich spectral structure up to 6 eV. In particular, the directional pairs develop energy-staggered minima: the $(yz, x)$ component undergoes pronounced suppression around 3.8–3.9 eV and 4.8–5.8 eV, whereas $(xy, z)$ and $(xz, y)$ exhibit distinct patterns of enhancement and suppression over the same range, confirming that directional anisotropy cannot be represented by a common spectral multiplier.

Upon entering the XUV-ENZ window (20.5–21.0 eV) [Fig. S8(b)], the magnitude of $\mathcal{A}_{\text{FOM}}$ drops below unity ($\log_{10} \mathcal{A}_{\text{FOM}} < 0$). Nevertheless, the figure of merit displays a sharp, directionally dependent evolution near the ENZ zero-crossings ($\sim$20.7 eV). The $(xy, z)$ pair is strongly suppressed near 20.6–20.7 eV before rising to a local maximum at 20.95 eV. Conversely, $(xz, y)$ reaches its maximum at 20.55 eV and develops a deep minimum around 20.7–20.8 eV, while $(yz, x)$ varies smoothly with a maximum near 20.85 eV. The distinct

energetic placement of these directional maxima demonstrates that proximity to the ENZ crossings dynamically reorders the directional optical response.

## B. GeSe

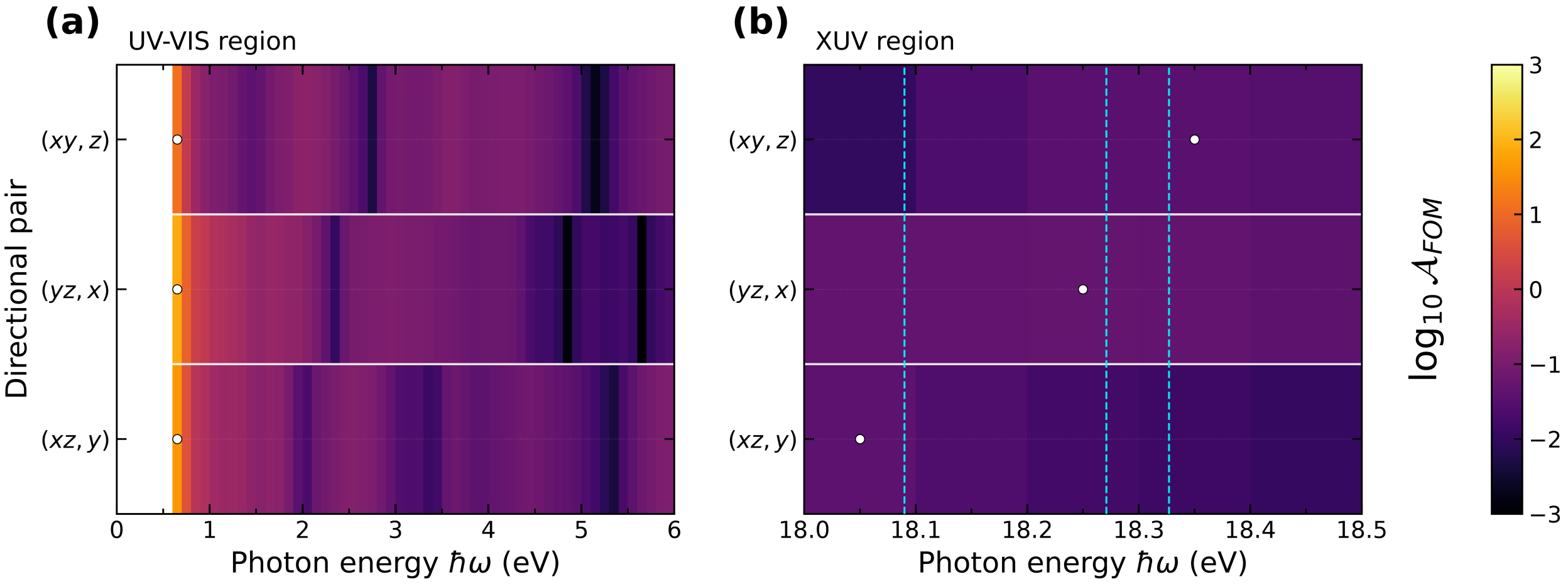


FIG. S9. Spectral and directional dependence of the anisotropy figure of merit ($\mathcal{A}_{\mathrm{FOM}}$) in orthorhombic GeSe: (a) UV-VIS and (b) XUV region. The color scale represents $\log_{10} \mathcal{A}_{\mathrm{FOM}}$ for the directional pairs $(xy, z)$, $(yz, x)$, and $(xz, y)$. White circles mark the maximum of each directional response within the displayed energy window. Cyan dashed segments in (b) indicate epsilon-near-zero crossings.

GeSe preserves the concentration of high $\mathcal{A}_{\mathrm{FOM}}$ near the band edge, but shifts the low-energy enhancement downward by $\sim$0.30 eV [Fig. S9(a)], directly tracking the reduction of the electronic band gap. Compared to GeS, the low-energy peak values in GeSe are lower on the linear scale and exhibit stronger directional contrast, with the $(yz, x)$ pair attaining the largest values. At higher energies (2–6 eV), GeSe develops narrow suppression regions in $(yz, x)$ near 2.3 eV, 4.8 eV, and 5.7 eV, demonstrating that anionic substitution reshapes both the overall energy scale and the fine spectral profile of the anisotropy.

In the XUV regime [Fig. S9(b)], the selected ENZ window of GeSe shifts downward to 18.0–18.5 eV, mirroring the redshift of the bulk plasmon. The ENZ zero-crossings (18.09 eV, 18.27 eV, and 18.33 eV) span a wider spectral interval than in GeS. GeSe exhibits a smoother XUV response grid: $(yz, x)$ maintains elevated values throughout the window with a maximum at 18.25 eV, $(xy, z)$ peaks at 18.35 eV, and $(xz, y)$ reaches its maximum at 18.05 eV.

The placement of these maxima relative to the zero-crossings indicates that the optimal directional pair in GeSe can lie on either side of the ENZ markers.

## C. Black Phosphorus

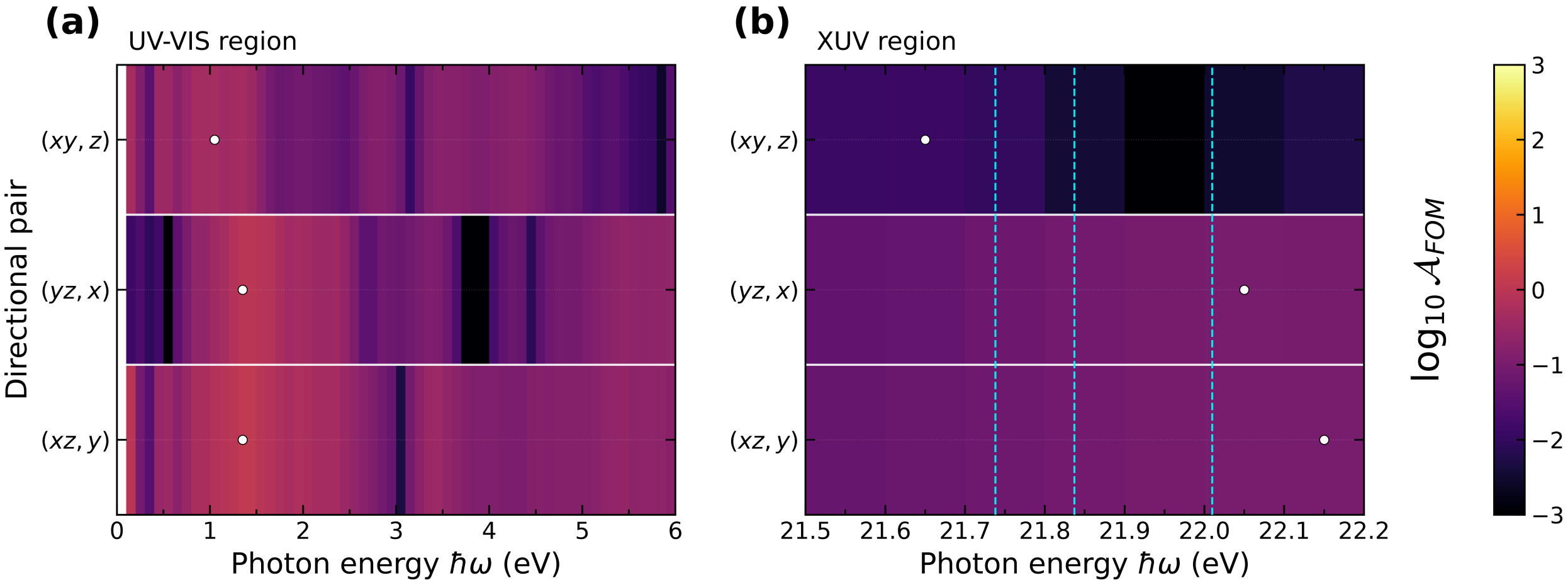


FIG. S10. Spectral and directional dependence of the anisotropy figure of merit ($\mathcal{A}_{\mathrm{FOM}}$) in orthorhombic bP: (a) UV-VIS and (b) XUV region. The color scale represents $\log_{10} \mathcal{A}_{\mathrm{FOM}}$ for the directional pairs $(xy, z)$, $(yz, x)$, and $(xz, y)$. White circles mark the maximum of each directional response within the displayed energy window. Cyan dashed segments in (b) indicate the epsilon-near-zero crossings.

Monoelemental black phosphorus displays a broader low-energy distribution compared to the binary monochalcogenides [Fig. S10(a)]. The $(xy, z)$ component reaches its maximum near 1.05 eV, while $(yz, x)$ and $(xz, y)$ peak near 1.35 eV and remain enhanced across 1–2 eV. Peak values lie near unity on the linear scale, reflecting smaller absolute anisotropy near the edge but a broader energetic span. Strong directional selectivity persists across the 3–4 eV range, where $(yz, x)$ exhibits a deep minimum near 3.8 eV while $(xz, y)$ remains large, and both $(xy, z)$ and $(xz, y)$ suffer suppression around 3.1 eV.

In the XUV ENZ window (21.5–22.2 eV) [Fig. S10(b)], bP exhibits the largest directional contrast among the three materials. The ENZ crossings (21.74 eV, 21.84 eV, and 22.01 eV) delimit a regime of sharp spectral separation: the $(xy, z)$ contribution peaks at 21.65 eV and then drops sharply toward the bottom of the logarithmic scale near 21.9–22.0 eV. In contrast, $(yz, x)$ and $(xz, y)$ increase monotonically over the same window toward maxima

at 22.05 eV and 22.15 eV, yielding a contrast of nearly two orders of magnitude between directional pairs.

### D. Comparative Synthesis

Overall, the material-by-material analysis confirms that both the absolute magnitude and the preferred directional pair of $\mathcal{A}_{\mathrm{FOM}}$ are strongly energy- and material-dependent. While low-energy enhancements shift systematically with chalcogen substitution (GeS$\rightarrow$ GeSe) following the fundamental band gap, high-energy XUV anisotropy is governed by the energetic splitting of the ENZ crossings ($\Delta E_{\mathrm{ENZ}} \approx 50$ meV in GeS, $\sim$200 meV in GeSe, $\sim 300$ meV in bP). The offset of the directional maxima from the precise zero-crossing energies demonstrates that full tensorial optimization of $\mathcal{A}_{\mathrm{FOM}}$ requires accounting for the full energy-dependent complex dielectric tensor.

## S7. ORBITAL ANALYSIS OF OPTICAL TRANSITIONS

To establish the electronic character of the states participating in the optical response, we evaluated the optically weighted orbital composition of initial and final states across selected photon-energy windows.

### A. GeS

Visible excitations in GeS (0–6 eV) engage strongly localized initial and final states [Fig. S11(a)]. The occupied initial states are dominated by S-3$p$ orbitals (75%) hybridized with Ge 4$s$ states (25%). The unoccupied final states consist predominantly of Ge 4$p$ character (75%) alongside hybridized $s$ states, leaving a negligible unresolved continuum fraction ($\sim 5\%$). The polarization-resolved curves ($x, y, z$) show distinct directional variations in their $s$-to-$p$ ratios, reflecting the anisotropic dipole selection rules near the absorption edge.

In the XUV ENZ window (20.5–21.0 eV) [Fig. S11(b)], a fundamental decoupling occurs between the initial and final state manifolds. The occupied initial states maintain their localized valence character, remaining predominantly $p$-derived with a finite $s$ contribution across all three polarizations. In sharp contrast, the final-state projections collapse out of

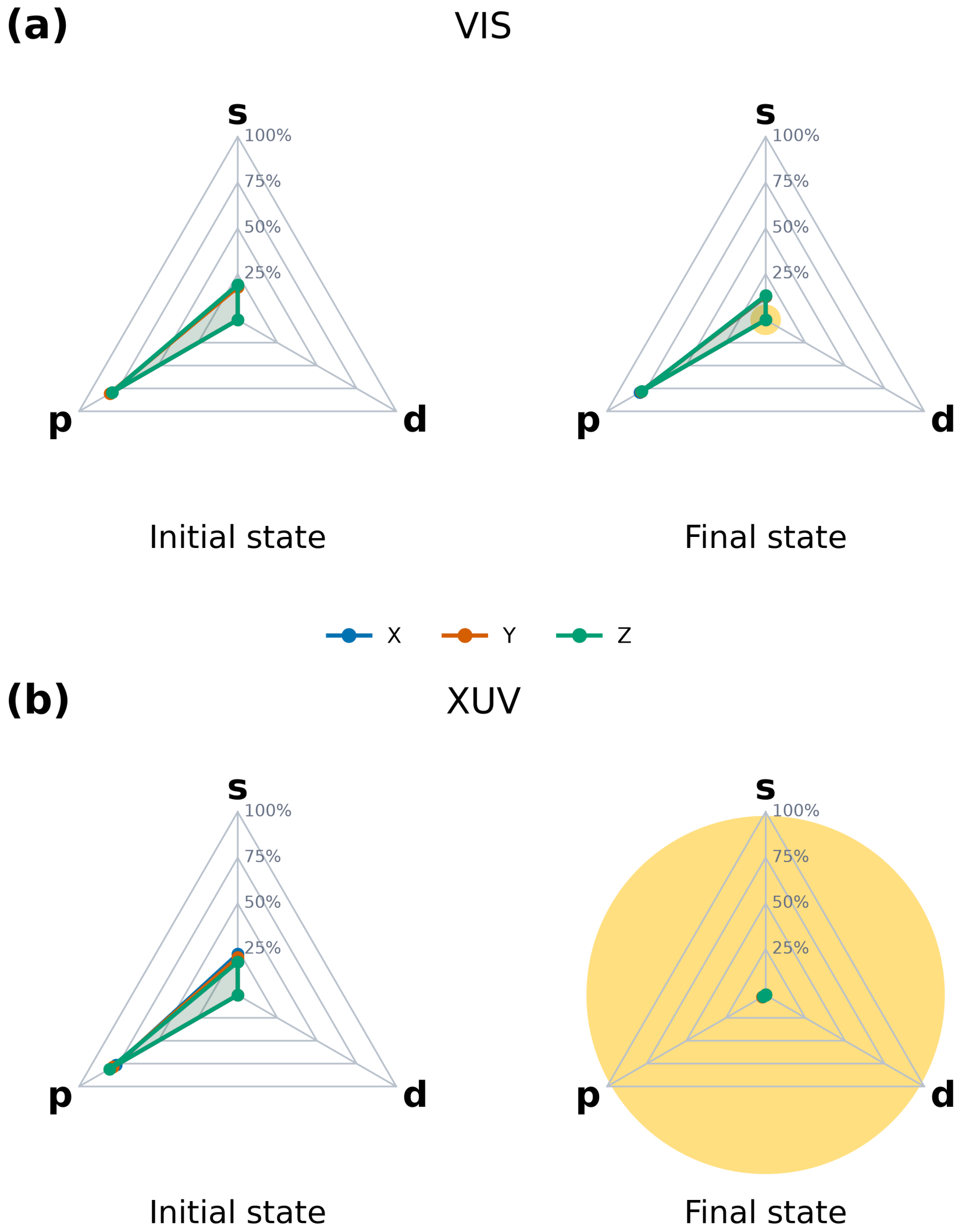


FIG. S11. Optically weighted orbital character of initial and final states contributing to optical transitions in orthorhombic GeS, integrated over (a) 0–6 eV and (b) 20.5–21.0 eV. Blue, orange, and green curves denote light polarized along $x$, $y$, and $z$, respectively. Radial coordinates represent the $s$, $p$, and $d$ fractions normalized to the total optical weight for each polarization. Yellow background disks indicate the unresolved continuum fraction, with radius proportional to its optical weight summed across all three polarizations. While initial states retain predominantly $p$-orbital valence character in both windows, XUV final states transition overwhelmingly into the unresolved continuum.

the localized $s, p, d$ atomic manifold, becoming overwhelmingly absorbed by the delocalized continuum disk ($> 90\%$ unresolved fraction). This unpolarized continuum erases final-state directional selectivity, driving macroscopic optical isotropization while the persistent initial-

state directional memory sustains the sub-100 meV ENZ root splitting.

## B. GeSe

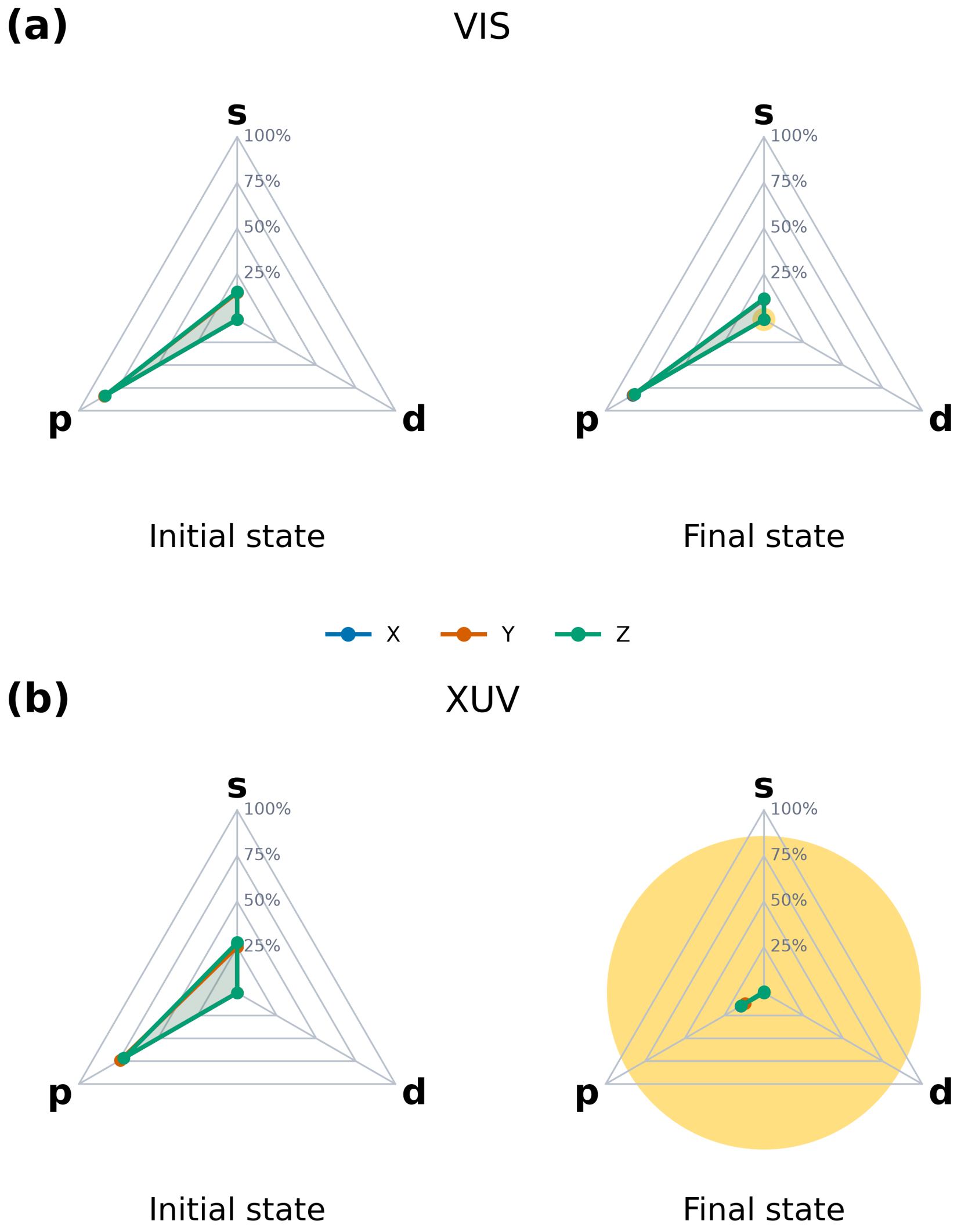


FIG. S12. Optically weighted orbital character of initial and final states contributing to optical transitions in orthorhombic GeSe, integrated over (a) 0–6 eV and (b) 18.0–18.5 eV. Blue, orange, and green curves denote light polarized along $x$, $y$, and $z$, respectively. Radial coordinates represent $s$, $p$, and $d$ fractions normalized to the total optical weight per polarization. Yellow background disks mark the unresolved continuum fraction. Initial states retain $p$-orbital character across both windows, whereas XUV final states collapse out of the atom-centered basis into the delocalized continuum.

Substituting sulfur with selenium preserves in GeSe the core orbital hierarchy while reflecting the larger spatial extent of the anion. In the low-energy range (0–6 eV) [Fig. S12(a)], initial valence states are dominated by Se $4p$ projections hybridized with Ge $4s$ states, whereas final states retain localized Ge $4p$ character. The overall unresolved fraction remains minimal, confirming that low-energy interband transitions in GeSe operate entirely within bound, localized valence-to-conduction manifolds.

In the XUV window (18.0–18.5 eV) [Fig. S12(b)], GeSe reproduces the dynamic isotropization signature observed in GeS. While initial states retain their anisotropic $p$-$s$ valence identity, the final-state weight collapses into the delocalized continuum. Because Se $4p$ orbitals are more polarizable than S $3p$ orbitals, the initial-state directional anisotropy in GeSe imparts stronger matrix-element variance, expanding the corresponding ENZ window to $\sim$200 meV.

## C. Black Phosphorus

The monoelemental framework of black phosphorus [Fig. S13] provides an elemental benchmark free of polar ionic fields. In the 0–6 eV window [Fig. S13(a)], both initial and final states originate exclusively from P $3p$ orbitals with minor P $3s$ admixture. Because the same chemical species and orbital channel define both sides of the optical gap, low-energy optical anisotropy in bP stems directly from the anisotropic lattice geometry rather than chemical electronegativity offsets.

Within its high-energy ENZ regime (21.5–22.2 eV) [Fig. S13(b)], bP follows the universal transition mechanism: initial states retain robust P $3p$ character, whereas final states transition fully into the continuum disk. The absence of polar screening in this pure $3p$ covalent network preserves strong initial-state matrix-element directionality, driving the maximum ENZ root splitting ($\sim$300 meV) across the series.

## D. Semicore Excitations in the 30–35 eV Window

At higher excitation energies (30–35 eV), a peculiar orbital regime emerges in GeS [Fig. S14(a)] and GeSe [Fig. S14(b)]. Unlike the ENZ plasmonic region where initial states are $p$-derived, the initial-state weight in the 30–35 eV window shifts decisively to $d$-orbital

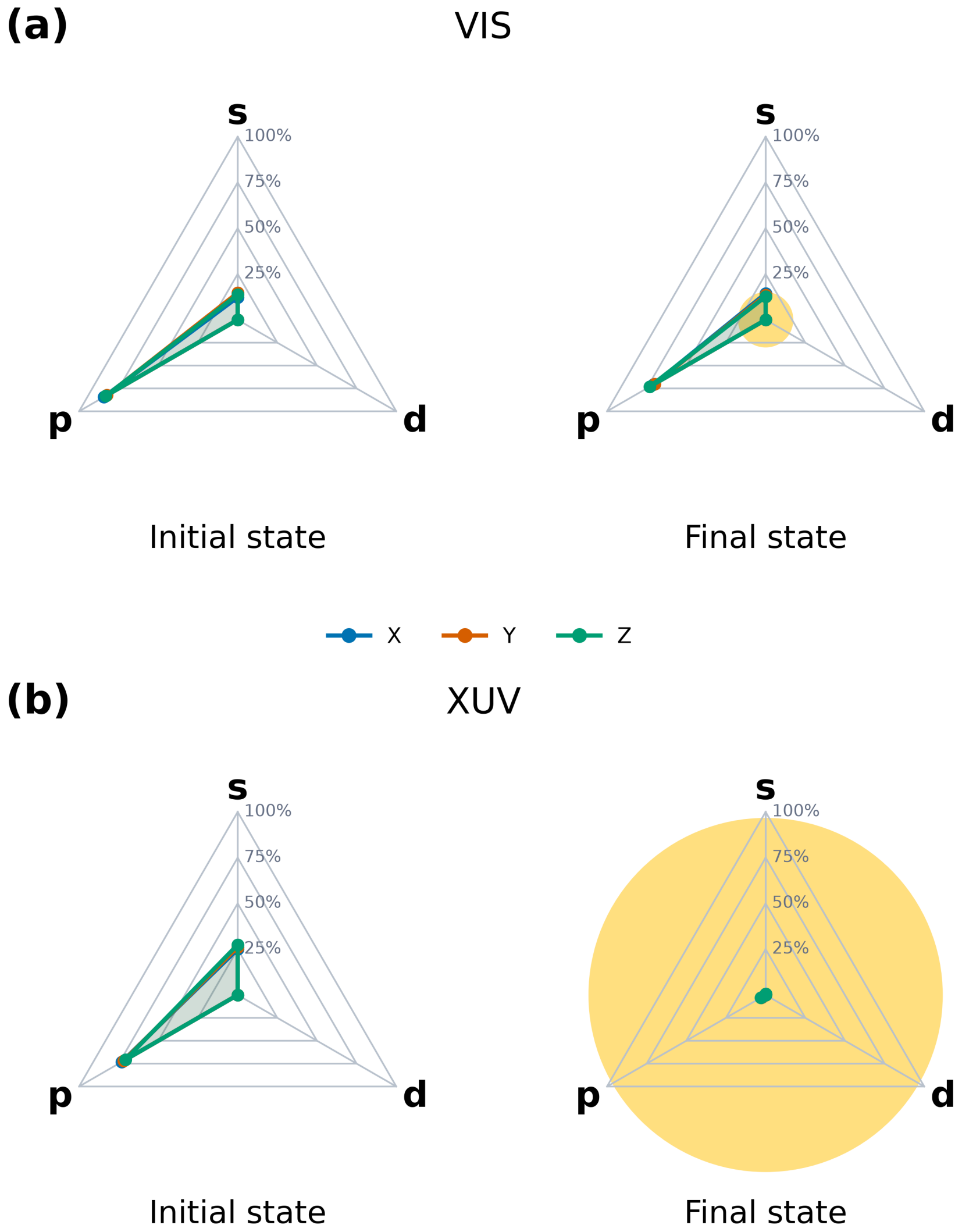


FIG. S13. Optically weighted orbital character of initial and final states contributing to optical transitions in orthorhombic bP, integrated over (a) 0–6 eV and (b) 21.5–22.2 eV. Blue, orange, and green curves denote light polarized along $x$, $y$, and $z$, respectively. Radial coordinates indicate $s$, $p$, and $d$ fractions normalized to the optical weight per polarization. Yellow background disks represent the unresolved continuum fraction. While initial states preserve P-3$p$ valence character in both ranges, XUV final states are absorbed into the continuum.

character ($\sim 80\%$), accompanied by minor $p$ and $s$ contributions.

This localized $d$-shell signature aligns with the deeply bound Ge 3$d$ semicore manifold identified in ground-state electronic structure calculations at $\sim$-25 eV below the Fermi level. Excitation from these core levels into high-lying conduction states accounts for the secondary loss-function peak observed near 30 eV in both monochalcogenides. The complete absence of

this feature in bP confirms its assignment, as elemental phosphorus lacks occupied semicore $d$-states.

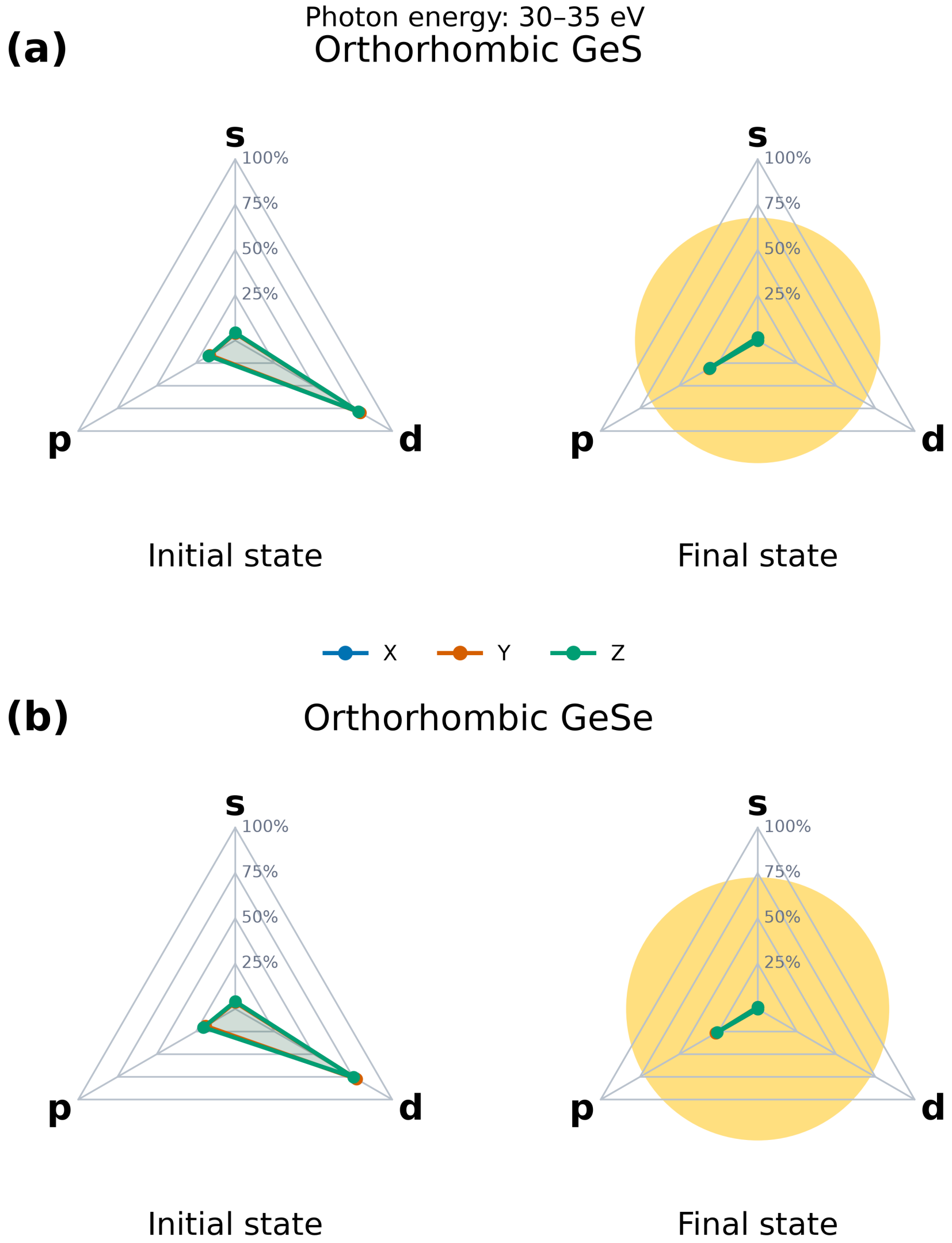


FIG. S14. Optically weighted orbital character of initial and final states contributing to transitions in orthorhombic (a) GeS and (b) GeSe, both integrated over the 30–35 eV semicore window. Blue, orange, and green curves denote light polarized along $x$, $y$, and $z$, respectively. Radial coordinates represent $s$, $p$, and $d$ fractions normalized to the optical weight per polarization. Yellow disks indicate the unresolved continuum fraction. Unlike the lower-energy ENZ windows, the initial states here are dominated by Ge $3d$ semicore orbital character ($\sim$80%), while the final states remain absorbed within the delocalized continuum.


}

\end{document}